\documentclass[11pt,letterpaper]{article}
\usepackage[margin=1in,top=.94in,bottom=.96in]{geometry}
\usepackage[T1]{fontenc}
\usepackage{lmodern,microtype,amsmath,mathtools,amssymb,amsthm}
\usepackage{booktabs,array,cite,xcolor,graphicx}
\usepackage{tikz}
\usetikzlibrary{arrows.meta}
\usepackage{pgfplots}
\pgfplotsset{compat=1.17}
\definecolor{navy}{HTML}{193F68}
\definecolor{teal}{HTML}{076D68}
\definecolor{rust}{HTML}{A24922}
\usepackage[colorlinks=true,citecolor=teal,urlcolor=teal,linkcolor=navy,
  pdfauthor={Xiantao Li},
  pdftitle={Query-Optimal Simulation of Non-Unitary Dynamics with Noncommuting Transport and Dissipation via Passive Quantum Feedback}]{hyperref}
\usepackage[capitalize,noabbrev]{cleveref}
\hypersetup{bookmarksdepth=2}
\numberwithin{equation}{section}
\newtheorem{theorem}{Theorem}[section]
\newtheorem{lemma}[theorem]{Lemma}
\newtheorem{corollary}[theorem]{Corollary}
\theoremstyle{definition}
\newtheorem{problem}[theorem]{Problem}
\newcommand{\ii}{\mathrm{i}}
\newcommand{\ee}{\mathrm{e}}
\newcommand{\dd}{\mathrm{d}}
\newcommand{\cD}{\mathcal D}
\newcommand{\cE}{\mathcal E}
\newcommand{\cH}{\mathcal H}
\newcommand{\cT}{\mathcal T}
\newcommand{\eps}{\varepsilon}
\newcommand{\ket}[1]{\lvert #1\rangle}
\newcommand{\bra}[1]{\langle #1\rvert}
\newcommand{\norm}[1]{\lVert #1\rVert}
\newcommand{\Herm}{\operatorname{Herm}}
\newcommand{\diag}{\operatorname{diag}}
\newcommand{\bmat}[1]{\begin{pmatrix}#1\end{pmatrix}}
\newcommand{\dt}{\,\dd t}
\newcommand{\ds}{\,\dd s}
\newcommand{\pd}{P_{\!D}}
\newcommand{\pe}{P_{\!E}}
\newcommand{\polylog}{\operatorname{polylog}}
\newcommand{\Rea}{\operatorname{Re}}

\newcommand{\RR}{W_A}
\newcommand{\WB}{W_B}
\newcommand{\E}{\mathbb E}
\allowdisplaybreaks[2]
\crefname{problem}{Problem}{Problems}
\Crefname{problem}{Problem}{Problems}
\crefname{lemma}{Lemma}{Lemmas}
\Crefname{lemma}{Lemma}{Lemmas}
\crefname{corollary}{Corollary}{Corollaries}
\Crefname{corollary}{Corollary}{Corollaries}
\newcommand{\Uopen}{\mathcal K}
\newcommand{\HH}{\mathrm H}
\newcommand{\Di}{\mathrm D}
\newcommand{\Vh}{\mathcal V_\tau}
\newcommand{\sh}{\mathsf S}
\newcommand{\window}{\mathsf B}
\newcommand{\clockket}{\ket{\widehat p}}
\newcommand{\ud}{\ket{u_n}}
\newcommand{\disk}{\mathcal Z}
\newcommand{\mgen}{M_\star}
\title{\vspace{-.53in}\bfseries Query-Optimal Simulation of Non-Unitary Dynamics\\
with Noncommuting Transport and Dissipation\\
via Passive Quantum Feedback}
\author{Xiantao Li\\[2pt]
\small Department of Mathematics, The Pennsylvania State University\\[-2pt]
\small University Park, PA 16802, USA}
\date{}
\begin{document}
\setlength{\abovedisplayskip}{8pt plus 2pt minus 3pt}
\setlength{\belowdisplayskip}{8pt plus 2pt minus 3pt}
\setlength{\belowdisplayshortskip}{5pt plus 2pt minus 2pt}
\maketitle
\vspace{-2.4em}
\begin{abstract}
Real-time evolution $e^{-iHT}$ and imaginary-time evolution
$e^{-KT}$ each admit efficient quantum algorithms.
Can a single circuit simulate $e^{-(iH+K)T}$ while retaining
their individual query complexities when $H$ and $K$ do not
commute? Low and Somma [arXiv:2508.19238] posed whether a
linear combination of Hamiltonian simulations can achieve a
square-root dependence on the dissipation scale given
square-root access to $K$.
Using passive quantum feedback, we attain their proposed
query bound and sharpen its precision dependence, even
for time-dependent generators.
For Hermitian $H(t)$ with $\|H(t)\|\le\alpha$ and
$0\preceq K(t)\preceq\beta I$, we block encode the
propagator of $-iH(t)-K(t)$ with unit normalization
and error $\varepsilon$.
At fixed accuracy, our circuit uses $O(1+\alpha T)$
queries to $H/\alpha$ and $O(1+\sqrt{\beta T})$ queries
to $I-K/\beta$ or $C/\sqrt{\beta}$ with $K=C^\dagger C$.
Both bounds are individually optimal for scales of at
least one. For standard advection-diffusion discretizations,
both costs grow at most linearly with the inverse mesh spacing.
We also prove the bounded polynomial approximation degree
$\Theta(\beta T\log(1/\varepsilon))$ predicted by Low and Somma,
establishing the optimal total query complexity
$\Theta(\alpha T+\beta T\log(1/\varepsilon))$ for ordinary
$K/\beta$ access at normalization two when $\beta T\ge1$.
Finally, for coupling to a sector with prescribed decay
$\Gamma=\gamma I$, we characterize the crossover between
coherent and dissipative query costs.
\end{abstract}

\section{Introduction}\label{sec:intro}

Unitary evolution fits naturally into the quantum circuit model.
In science and engineering, however, many evolution equations
are non-unitary. A common situation is that reversible dynamics
and dissipation act simultaneously, with the latter often arising
from diffusion. While efficient quantum algorithms are available
for simulating each of these processes separately, their interaction
poses additional challenges.

To illustrate this interaction, consider the transport of a passive
tracer by a shear flow. On the periodic two-torus, the tracer
concentration $u$ satisfies the advection--diffusion equation
\begin{equation}\label{eq:pde}
 \partial_t u+\sin(y)\,\partial_x u=\kappa\Delta u,
 \qquad \kappa>0.
\end{equation}
The two terms play distinct roles in the evolution.
Advection transports the tracer reversibly, while diffusion
smooths out spatial variations in its concentration.
Indeed, integration by parts gives
\[
 \frac{\dd}{\dd t}\norm{u(t)}_{L^2}^2
 =-2\kappa\norm{\nabla u(t)}_{L^2}^2.
\]
The advection term makes no direct contribution to the energy
decay because $\sin(y)\partial_x$ is skew-adjoint.
Yet the shear can stretch the tracer into thin filaments,
creating large spatial gradients and thereby accelerating
dissipation. This interaction is reflected in the
noncommutativity of the two operators,
\[
 \Big[\Delta,\sin(y)\partial_x\Big]
 =2\cos(y)\partial_{xy}-\sin(y)\partial_x.
\]

The connection to quantum simulation becomes particularly
transparent after spatial discretization.
On a uniform grid of spacing $h$, let $D_x$ denote the
centered periodic difference operator and $\nabla_h$ the
forward difference gradient. The resulting system of
ordinary differential equations takes the form
\[
 \dot x=(-\ii H_h-K_h)x,\qquad
 -\ii H_h=-\diag(\sin y)D_x,\qquad
 K_h=C_h^\dagger C_h,\quad C_h=\sqrt\kappa\,\nabla_h.
\]
Since $D_x^\dagger=-D_x$ and $D_x$ commutes with
$\diag(\sin y)$, the matrix $H_h$ is Hermitian.
Moreover, $-\nabla_h^\dagger\nabla_h$ is the standard
discrete Laplacian, so $K_h$ is positive semidefinite.
Thus, the generator consists of a skew-Hermitian part
associated with reversible transport and a negative
semidefinite part associated with diffusion.

An important feature of this example is that the two
operators have different scales as the spatial grid is
refined. Expressing the difference operators as linear
combinations of shifts gives block encodings with
normalization factors
\[
 \alpha=O(h^{-1}),\qquad
 \beta=O(\kappa h^{-2}),\qquad
 \sqrt\beta=O(\sqrt\kappa/h)
\]
for $H_h$, $K_h$ and $C_h$, respectively.
Although the norm of the diffusion operator grows
quadratically with the inverse mesh spacing, access to
its factor $C_h$ allows us to simulate diffusion with
a query complexity that grows only linearly with $h^{-1}$
at fixed time and accuracy, just as for transport.

This observation motivates the central question of this paper.
\emph{Can a single quantum circuit retain the individual
query complexities of transport and diffusion when the
two generators do not commute?}
We show that this is possible, even when both generators
depend on time.

\subsection{Two non-unitary evolution problems}\label{sec:problem}
For evolution over time $T>0$ with $\norm{H(t)}\le\alpha$ and
$0\preceq K(t)\preceq\beta I$, we write $a=\alpha T$, $b=\beta T$
and $L=\log(1/\eps)\ge2$, where $\eps$ is the target error.
We first consider constant $H$ and $K$.
At fixed accuracy, Hamiltonian simulation requires $O(1+a)$
queries to a block encoding of $H/\alpha$
\cite{lowChuangQubitization}.
On the other hand, given a block encoding of $\sqrt{K/\beta}$,
the dissipative evolution $\ee^{-TK}$ can be implemented with
$O(1+\sqrt b)$ queries
\cite[Appendix~D.2]{anLiuWangZhao}.
When $H$ and $K$ commute, we have
\[
 \ee^{-T(\ii H+K)}=\ee^{-\ii TH}\ee^{-TK},
\]
and we can simply compose the two block encodings while
retaining their respective query complexities.

In many applications, however, the two operators do not commute.
In advection--diffusion, for example, a spatially varying velocity
field continually changes the gradients on which diffusion acts.
Can we still retain the individual query complexities when the
two processes evolve simultaneously?

Low and Somma~\cite[Sec.~1.1.6]{lowSomma} asked whether
a linear combination of Hamiltonian simulations (LCHS)
can use square-root access to $K$ to block encode
$\ee^{-T(\ii H+K)}$ in $O(a+\sqrt{bL}+L)$ total queries.
We seek separate query bounds for the two operators, allowing
both to depend on time. We first formulate the problem using
a shifted encoding of the dissipative operator.

\begin{problem}[Coherent evolution with direct loss]
\label[problem]{prob:two}
Given block encodings of the Hermitian contractions
\[
 A(t)=H(t)/\alpha,\qquad
 B(t)=I-K(t)/\beta,\qquad 0\preceq B(t)\preceq I,
\]
construct a block encoding of the propagator
\begin{equation}\label{eq:two}
 W(T)=\cT\exp\!\left[-\int_0^T
 \bigl(\ii\alpha A(t)+\beta(I-B(t))\bigr)\dt\right]
\end{equation}
to operator norm error $\varepsilon$, where $\cT$ denotes
time ordering with later times acting on the left.
The same circuit must implement the propagator for all initial
states. We count queries to $A$ and $B$ separately.
\end{problem}

A block encoding of the propagator also allows us to
estimate observables directly. For example, given
$x(T)=W(T)x_0$, we can estimate linear and quadratic
functionals
\[
 \langle g,x(T)\rangle,\qquad
 \langle x(T),O x(T)\rangle
\]
to fixed additive accuracy without preparing the
normalized solution state and incurring the associated
amplification cost~\cite{alaseExpectation,kharaziReaction,mesh}.

The shifted encoding arises naturally when the dissipative
operator admits a factorization $K=C^\dagger C$.
Indeed, suppose that $\Pi UJ=C/\sqrt\beta$, where $J$ is an
input isometry and $\Pi$ is an orthogonal projection onto the
output subspace. Then
\[
 J^\dagger U^\dagger(I-2\Pi)UJ=I-2K/\beta.
\]
Averaging this block with the identity gives a block encoding
of $B$ at constant query cost.
This construction includes the principal square root $C=\sqrt K$.
For diffusion, we can also use the discrete gradient
$C_h=\sqrt\kappa\,\nabla_h$ directly. 

The choice of access model is essential to fast-forwarding.
With only an ordinary block encoding of $K/\beta$, even scalar
diffusion requires $\Omega(bL)$ queries for $b\ge1$
(\cref{thm:bounded-exponential}).

Loss can also act indirectly. Suppose dissipation is confined
to a sector $\cE$ coupled to $\cD$. Amplitude transferred to
$\cE$ can decay or return to $\cD$ after a delay. In scattering,
for example, a complex absorbing potential damps outgoing waves
in an exterior region~\cite{mugaCAP}. The same structure describes
slow variables coupled to rapidly relaxing ones.

To see how the coupling and decay rate enter the cost, consider
constant $V:\cD\to\cE$ and $\Gamma\succ0$. For this illustration take
\[
 \dot x_E=-\Gamma x_E-\ii Vx_D,\qquad x_E(0)=0.
\]
Eliminating $x_E$ introduces the following memory term in
the equation for $x_D$,
\[
 -\int_0^t V^\dagger\ee^{-(t-s)\Gamma}Vx_D(s)\ds.
\]
Schade et al.~\cite{schadeMemory} use the reverse construction
for oscillator networks, introducing auxiliary variables for
an exponential sum approximation of the memory kernel.
Here the kernel integrates to
\[
 \int_0^\infty V^\dagger\ee^{-s\Gamma}V\ds
 =V^\dagger\Gamma^{-1}V.
\]
For scalar coupling $v$ and decay rate $\gamma$, this reduces
to $|v|^2/\gamma$. Faster decay shortens the memory and reduces
the effect of a fixed coupling. We therefore measure the coupling
through $\Gamma^{-1/2}V$ and allow arbitrary initial data in both sectors.

\begin{problem}[Coupling to a decaying sector]
\label[problem]{prob:memory}
On $\cH=\cD\oplus\cE$, let $H_D$ and $H_E$ be known Hermitian
matrices and let $\Gamma\succeq0$ be a known amplitude decay
operator, all possibly time dependent.
Given a block encoding of a contraction
$R(t):\cD\to\cE$ and a coupling scale $\omega\ge0$,
construct a block encoding of the full propagator of
\begin{equation}\label{eq:memory}
 \frac{\dd}{\dd t}\bmat{x_D\\x_E}
 =-\bmat{\ii H_D&\ii V^\dagger\\
         \ii V&\Gamma+\ii H_E}
 \bmat{x_D\\x_E},
 \qquad V=\omega\sqrt\Gamma\,R,
\end{equation}
to operator norm error $\varepsilon$.
The propagator must recover both amplitudes at time $T$
for arbitrary initial data in $\cD\oplus\cE$.
\end{problem}

We introduce the dimensionless coupling scale
$\mu=\omega^2T$.
For constant data with $\Gamma\succ0$, choosing the tight
normalization $\omega=\norm{\Gamma^{-1/2}V}$ gives
\[
 \mu=T\norm{V^\dagger\Gamma^{-1}V}.
\]
In particular, when $\Gamma=\gamma I$, we have
$\mu=T\norm{V}^2/\gamma$.
The factorization in \eqref{eq:memory} also accommodates
singular $\Gamma$ without requiring its inverse.
Our goal is to exploit the rapid relaxation in $\cE$ to
reduce the number of coupling queries while resolving the
full dynamics of both sectors.

\subsection{Main algorithmic ideas}

We combine the moment-matching principle from our work on
unitary dilations~\cite{dil,wuLiStokes,qianLiDiffusion} with
Low's feedback formulation of multivariate quantum signal
processing~\cite{mqsp}. We match moments indexed by
the number of oracle passages.

We separate the known dynamics from the operators supplied by
the oracles. On time steps with step size $\tau$, we
assign a factor $z$ to each oracle passage. Eliminating the
feedback variables gives the transfer function
$G_\tau(z)=\sum_{k\ge0}G_kz^k$ in \eqref{eq:feedbackseries}.
With unit delays, $G_k$ collects all paths with exactly $k$
oracle passages, as shown in \eqref{eq:feedback-coefficients}.
Our target is $G_\tau(1)$, i.e., the 
propagator. By \cref{lem:feedback-moments}, matching auxiliary
moments through order $d$ gives each of $G_0,\ldots,G_d$
its correct weight. We implement these moments with
Low's finite clock in \cref{sec:finite-clock}.

How long must the clock be? Different feedback systems can give
the same propagator at $z=1$ yet grow at different rates near
that point. For \cref{prob:two}, we use a partial reflection to
make the dissipative contribution to the growth exponent
quadratic in the disk radius $\rho$. On $|z-1|\le\rho$,
\cref{lem:growth,lem:clock} then give
\[
 \norm{G_\tau(z)}\le\exp\!\left(O(a\rho+b\rho^2)\right),
 \qquad n=O\!\left(a+L/\rho+b\rho\right)
\]
for sufficiently small $\rho$ and a sufficiently fine grid.
For large $b$, balancing the last two terms gives
$n=O(a+\sqrt{bL})$. For \cref{prob:memory}, we use relaxation
in the decaying sector to obtain the same square-root dependence
on $\mu$.

We develop the feedback representation in \cref{sec:framework}
and relate clock length to query counts in \cref{sec:main}.
We assign separate delays to the oracles in \cref{sec:delay}.
In \cref{sec:record} we retain the lost amplitude along with the
endpoint and amplify the resulting isometry to unit normalization.

\subsection{Main results and physical interpretations}
\label{sec:related}

We first state the query bounds at fixed accuracy to highlight
their dependence on the physical scales. The first result follows
from \cref{thm:main} by setting the coupling to zero.

\begin{theorem}[Transport and diffusion, informal]
\label{thm:informal-direct}
There exists a quantum algorithm that constructs a block encoding
of the propagator in \cref{prob:two} with unit normalization
using, at fixed accuracy,
\[
 Q_A=O(1+a),\qquad Q_B=O(1+\sqrt b)
\]
queries to the coherent and dissipative operators, respectively.
Both bounds hold simultaneously for time-dependent,
noncommuting operators. Each is worst-case optimal when
its corresponding scale is at least one.
\end{theorem}

To see why the separate bounds matter, consider the interaction
picture~\cite{lowWiebe}. If $U_H(t)$ denotes the coherent
propagator, a direct implementation of
$U_H(t)^\dagger B(t)U_H(t)$ uses $U_H(t)$ and its inverse at
every loss query. In \eqref{eq:costs} the coherent count is
independent of $b$. Summing the two bounds gives the total cost
proposed by Low and Somma~\cite[Sec.~1.1.6]{lowSomma} with a
sharper dependence on precision. Our construction uses passive
feedback. Their question about LCHS itself is separate.

\paragraph{Diffusion- and convection-dominated regimes.}
We return to the shear flow in \eqref{eq:pde}.
Let $\ell_0$ be the characteristic length, $U_0$ the peak
velocity, and $\kappa_{\rm phys}$ the physical diffusivity.
The relative importance of convection and diffusion is
characterized by the P\'eclet number
\[
 \mathrm{Pe}
 =\frac{U_0\ell_0}{\kappa_{\rm phys}}
 =\frac{T_{\rm diff}}{T_{\rm adv}},
 \qquad
 T_{\rm adv}=\frac{\ell_0}{U_0},\qquad
 T_{\rm diff}=\frac{\ell_0^2}{\kappa_{\rm phys}}.
\]
Using $\ell_0$ and $T_{\rm adv}$ as units, we have
$\kappa=1/\mathrm{Pe}$.
Let $N_h=\ell_0/h_{\rm phys}$ denote the number of grid
intervals per characteristic length.
Over one advection time, the maximum advective displacement
and the characteristic diffusion length, measured in grid
intervals, are respectively
\[
 \frac{U_0T_{\rm adv}}{h_{\rm phys}}=N_h,\qquad
 \frac{\sqrt{\kappa_{\rm phys}T_{\rm adv}}}{h_{\rm phys}}
 =\frac{N_h}{\sqrt{\mathrm{Pe}}}.
\]
\Cref{thm:informal-direct} therefore gives
\[
 Q_A=O(1+N_h),\qquad
 Q_B=O\!\left(1+\frac{N_h}{\sqrt{\mathrm{Pe}}}\right).
\]
In the convection-dominated regime $\mathrm{Pe}\gg1$,
the transport contribution determines the leading query
bound. In the diffusion-dominated regime $\mathrm{Pe}\ll1$,
the diffusion contribution becomes dominant.
In both regimes, the query bounds scale linearly with the
corresponding physical distances measured in grid intervals.

\paragraph{Coupling to a decaying sector.}
We next consider \cref{prob:memory}.
Here the strength of the coupling and the rate of relaxation
jointly determine the simulation cost.

\begin{theorem}[Coupling to a decaying sector, informal]
\label{thm:informal-memory}
There exists a quantum algorithm that constructs a block encoding
of the full propagator in \cref{prob:memory} with unit
normalization using, at fixed accuracy,
\[
 Q_R=O(1+\sqrt{\mu}),\qquad \mu=\omega^2T,
\]
queries to the coupling oracle.
This bound is worst-case optimal for $\mu\ge1$ when the
known decay rate is allowed to vary.

For a prescribed decay rate $\Gamma=\gamma I$, $\gamma>0$,
suppose that we have access to a block encoding of $V(t)/J$,
where $\norm{V(t)}\le J$.
The optimal worst-case query complexity at fixed accuracy is
\[
 Q_V=\Theta\!\left(
 \min\left\{JT,J\sqrt{\frac{T}{\gamma}}\right\}\right),
\]
provided that $\min\{JT,J^2T/\gamma\}\ge1$.
\end{theorem}

If $H_D(t)$ is also supplied through a block encoding
with $\norm{H_D(t)}\le\alpha_D$, our algorithm additionally
uses $O(1+\alpha_D T)$ queries to this oracle at fixed
accuracy, while retaining the coupling query bound
$O(1+\sqrt{\mu})$.
This follows from \cref{thm:main} by including
$H_D\oplus0$ in the coherent part of the generator.

\paragraph{Self-energy interpretation.}
The same result admits an interpretation in terms of the
self-energy of the coupled system.
For constant coefficients, eliminating the decaying sector
in the resolvent of \eqref{eq:memory} gives the effective
Hamiltonian on $\cD$,
\(
 H_{\rm eff}(z)=H_D+\Sigma(z),\,
 \Sigma(z)=V^\dagger(zI-H_E+\ii\Gamma)^{-1}V.
\) 

\paragraph{Ordinary access to the dissipative operator.}
We finally examine how the query complexity changes when
the dissipative operator is supplied through an ordinary
block encoding of $K/\beta$.
This question leads to a problem in bounded polynomial
approximation identified by Low and Somma
\cite[Eq.~(181) and subsequent discussion]{lowSomma}.

\begin{theorem}[Ordinary loss access, informal]
\label{thm:informal-ordinary}
Suppose that $K/\beta$ replaces $B$ in \cref{prob:two}.
For $b\ge1$, the optimal worst-case total query complexity
at normalization two is
\[
 \Theta\!\left(a+b\log(1/\varepsilon)\right).
\]
The upper bound holds for time-dependent generators, and
constant generators suffice for the lower bound.
\end{theorem}

The key difficulty already appears in scalar diffusion.
A quantum circuit approximating $\ee^{-bx}$ for $x\in[0,1]$
must remain bounded by its normalization throughout $[-1,1]$
as a consequence of unitarity.
In \cref{thm:bounded-exponential}, we prove that the minimum
degree of a polynomial satisfying
\[
 \max_{x\in[0,1]}|p(x)-\ee^{-bx}|\le\varepsilon,\qquad
 \max_{x\in[-1,1]}|p(x)|\le2
\]
is $\Theta(bL)$ for $b\ge1$, establishing the degree scaling
predicted by Low and Somma.
We obtain the lower bound by analytic continuation across
zero and the matching upper bound through a quantum circuit
using their LCHS kernel.

\subsection{Related works}\label{sec:literature}

\paragraph{Multivariate quantum signal processing.}
Our work is motivated by two questions raised by Low and
Somma~\cite[Sec.~1.1.6 and Eq.~(181)]{lowSomma} concerning
fast-forwarding with square-root access and the optimal
complexity of bounded exponential approximation.

Low~\cite[Sec.~1.2.3]{mqsp} subsequently identified separate
oracles and square-root access as opportunities to improve
differential equation solvers through multivariate quantum
signal processing (MQSP).

Low developed the delayed Toeplitz lift, the scheduling
of multiple oracles and the Cayley junctions for Hamiltonian
simulation~\cite[Theorem~2.2 and Lemma~5.2]{mqsp}.
His multi-oracle Volterra solver
\cite[Theorem~6.13]{mqsp} also assigns individual query
budgets to the generator and state preparation oracles.
We build on this framework by designing dissipative ports
that exploit the positivity of the loss operator and the
relaxation of the coupled sector. These constructions allow
us to attain the individual query complexities of transport
and dissipation in a single block encoding of the full
propagator.

\paragraph{Hyperbolic relaxation and the diffusion limit.}
The hyperbolic heat equation used by Jin and Liu
\cite[Eqs.~(11)--(14)]{jinLiuHyperbolic} in analog quantum
simulation provides a direct connection between our two problems.
With $D$ a discrete gradient and $C=\sqrt\kappa D$, the
relaxation system takes the form
\[
 \dot u=-C^\dagger w,\qquad
 \theta\dot w=Cu-w,
\]
where $\theta>0$ is the relaxation time.
Setting $v=-\sqrt\theta\,w$ gives \cref{prob:memory} with
$V=-\ii C/\sqrt\theta$ and $\Gamma=I/\theta$.
In the formal limit $\theta\to0$, we recover the instantaneous
feedback law $w=Cu$ and hence the dissipative evolution
$\dot u=-C^\dagger Cu$ in \cref{prob:two}.

Interestingly, the coupling scale in our algorithm is
\[
 \mu=T\norm{V^\dagger\Gamma^{-1}V}
     =\kappa T\norm D^2,
\]
independently of the relaxation parameter.
Thus the query complexity remains bounded in the
diffusion limit for a fixed spatial discretization,
even though both the propagation speed and the
relaxation rate diverge.
The same observation applies when a coherent term
$-\ii Hu$ is added to the first equation, yielding
\cref{prob:two} in the diffusion limit.

\paragraph{Schr\"odingerization.}
Jin, Liu and Yu~\cite{jinLiuYu} introduced
Schr\"odingerization, which embeds non-unitary dynamics
into unitary evolution in one additional dimension.
In subsequent work, Jin et al.~\cite[Theorems~2.2 and~4.1,
Table~1]{jinSmooth} developed smooth auxiliary
initializations that achieve near-optimal matrix query
complexity, with optimal logarithmic precision dependence
for time-independent generators.
In our construction, the auxiliary coordinate counts
oracle passages, allowing us to optimize the query
complexities of the coherent and dissipative operators
separately.

\paragraph{Linear combinations of Hamiltonian simulations.}
An, Liu and Lin~\cite[Theorem~1]{lchs} introduced LCHS
and expressed the nonunitary propagator as a Cauchy average
of Hamiltonian evolutions generated by $H+kK$.
An, Childs and Lin~\cite[Theorem~6, Eq.~(32)]{lchs2}
developed exact integral representations with faster
decaying kernels.
We revisit the moment-matching interpretation of these
formulas~\cite{dil} in \cref{sec:moments}.
An, Childs, Lin and Ying~\cite{anChildsLinYing} extended LCHS
to matrix functions with Laplace representations. Ni and
Ying~\cite{niYingWeyl} used Weyl calculus to obtain formulas
for analytic functions and time-dependent dissipative evolution.

By allowing an approximation error in the integral
representation, Low and Somma
\cite[Theorems~2--4]{lowSomma} obtained a frequency cutoff
of $O(L)$ with constant normalization.
For time-independent generators, Apel and Berntson
\cite{apel} optimized the product of the frequency cutoff
and the absolute kernel weight within an admissible class
of kernels. Ni and Ying
\cite[Theorem~1.1 and Corollary~1.2]{minimax}
established the corresponding minimax result over measures.
For a given kernel, the primitive query cost still depends on
how we access $K$, as the ordinary-access bound in
\cref{thm:bounded-exponential} illustrates.

\paragraph{Fast-forwarding dissipative dynamics.}
An, Onwunta and Yang
\cite[Theorem~8 and Corollary~11]{anOnwuntaYang}
developed fast-forwarding algorithms for dissipative
differential equations under a uniformly negative
logarithmic norm. Their algorithms exploit exponential
relaxation to accelerate history-state and final-state
preparation. Our results allow positive semidefinite
dissipation, including systems with conserved modes,
as in \eqref{eq:pde}.

For purely dissipative evolution, An, Liu, Wang and Zhao
\cite[Appendix~D.2]{anLiuWangZhao} obtained a square-root
speedup for autonomous problems using a Hermitian square
factor.
More recently, Gao and Ji
\cite[Theorem~6.11 and Proposition~6.13]{free}
established the optimal query complexity for time-ordered
heat evolution with Lipschitz coefficients and shifted
access, including the full precision dependence at unit
normalization. Their shifted operator $I-2K/\Lambda'$
coincides with $B$ when $\Lambda'=2\beta$.
They also established lower bounds for ordinary access.
We consider the simultaneous action of noncommuting
transport and dissipation and seek optimal query counts
for both operators.

\paragraph{Absorbing boundary conditions.}
An important example of nonunitary dynamics arises in
quantum simulations of scattering and electron emission.
To confine the computation to a finite domain, one often
introduces a complex absorbing potential in an exterior
layer,
\[
 \ii\partial_t\psi
 =\left(-\frac12\Delta+V_R(x,t)-\ii V_I(x)\right)\psi,
 \qquad V_I(x)\ge0.
\]
An, Liu and Lin~\cite[Eq.~(10) and Theorem~3]{lchs}
applied LCHS to this problem, exploiting the diagonal
structure of the absorbing potential through the
interaction picture.
In earlier work with Jin, Liu and Yu~\cite{jinLiLiuYuABC},
we developed quantum algorithms based on
Schr\"odingerization for three classes of artificial
boundary conditions, including complex absorbing
potentials, perfectly matched layers and
Dirichlet-to-Neumann maps.

These boundary treatments also illustrate the connection
between our two problems.
A complex absorbing potential provides a direct realization
of \cref{prob:two}, with $K=V_I$ and the square root
readily available from the potential values.
Alternatively, separating the interior and exterior
degrees of freedom leads to a coupled system of the form
\eqref{eq:memory} when the exterior coupling admits the
prescribed factorization.
Eliminating the exterior variables gives a memory kernel,
as in the construction of the Dirichlet-to-Neumann map
in~\cite[Sec.~2.3]{jinLiLiuYuABC}.

\paragraph{Other approaches to noncommuting dynamics.}
For constant noncommuting generators, Hu and Jin
\cite[Theorem~5, Eqs.~(30)--(31)]{aps} developed an
amplitude--phase separation method that achieves
square-root dependence on the dissipative scale.
Writing $u_r=\norm{x(0)}/\norm{x(T)}$, their algorithm
reports a complexity of
\[
 O\!\left(u_r\left(\sqrt{bL}
       +\frac{aL}{\log L}\right)\right)
\]
in calls to their controlled family of heat evolutions.
Wang et al.~\cite[Corollary~III.1]{wangPoisson}
analyzed the implementation of this family through
quantum singular value transformation.
In their construction, the cost of each heat evolution
multiplies the number of calls in the interaction-picture
expansion.

Jin, Ma and Zuazua
\cite[Sec.~4.5.2, Corollary~4.4]{jin2026transmutation}
developed a transmutation approach that combines all
Strang splitting paths into a single linear combination,
avoiding intermediate postselection.
The required number of splitting steps depends on the
nested commutators of $H$ and $K$.

The main distinction of our approach is that we attain
the individual query complexities of the coherent and
dissipative evolutions simultaneously, even for
time-dependent, noncommuting generators.
In particular, at fixed accuracy, a single circuit uses
$O(1+a)$ coherent queries and $O(1+\sqrt b)$ dissipative
queries, with neither count depending on the other
physical scale.
As we establish in \cref{thm:main}, both bounds remain
individually optimal when the dependence on precision
is taken into account, provided the corresponding
scale is at least one.

\section{Passive feedback and dilations}\label{sec:framework}

\subsection{A feedback representation}
Our starting point is the feedback formulation developed
by Low in multivariate quantum signal processing
(MQSP)~\cite[Sec.~1.1]{mqsp}.
The basic idea is to separate the known part of the
dynamics from the operators supplied through quantum
oracles.

To illustrate this idea, consider a linear dynamical
system with an auxiliary input $u(t)$ and output $v(t)$,
\begin{equation}\label{eq:open-continuous}
 \dot x=G_{\rm op}(t)x+C(t)u,\qquad
 v=D(t)x+E(t)u,
\end{equation}
where all four operators are known.
We refer to \eqref{eq:open-continuous} as the
\emph{extended system} with its ports open.
We introduce a feedback law
\[
 u(t)=\mathcal F(t)v(t),
\]
where $\mathcal F(t)$ will be implemented using the available
quantum oracles.
Eliminating the auxiliary signals gives the effective
dynamics
\begin{equation}\label{eq:closed-continuous}
 \dot x=\left[G_{\rm op}+
 C\mathcal F(I-E\mathcal F)^{-1}D\right]x,
\end{equation}
provided that the inverse exists.
Here and below we suppress the time dependence of
the operators when convenient.

A simple example is the dissipative evolution
$\dot x=-\beta(I-B)x$, which admits the feedback
representation
\[
 \dot x=-\beta x+\sqrt\beta\,u,\qquad
 v=\sqrt\beta\,x,\qquad u=Bv.
\]
The first two equations describe a known extended system,
and the last equation introduces the dissipative
operator through feedback. Physically, the feedback is a constitutive equation that provides the model closure. 

More generally, we seek an extended system and a feedback
law that recover the desired physical generator in
\eqref{eq:closed-continuous}.
We construct the feedback laws for \cref{prob:two,prob:memory}
in \cref{sec:ports}.

We impose the standard scattering passivity condition
from control theory~\cite[Eqs.~(1.2)--(1.3)]{staffans2013passive},
\begin{equation}\label{eq:passive-intro}
 \frac{\dd}{\dd t}\norm{x(t)}^2
 \le \norm{u(t)}^2-\norm{v(t)}^2.
\end{equation}
In physical terms, the rate of change of the stored
energy cannot exceed the net power supplied through
the ports. 
We further require $\norm{\mathcal F(t)}\leq1$.
Consequently, closing the feedback gives
$\norm{u(t)}\leq\norm{v(t)}$, and the physical
evolution is dissipative.

\subsection{Discretization of the extended system}
By variation of constants, the endpoint $x_T$ and the
entire output signal $v$ depend linearly on the initial
state $x_0$ and the input signal $u$.
To represent these signals on a finite quantum register,
we divide the physical time interval $[0,T]$ into $M$
uniform subintervals of length $\tau=T/M$ and discretize
the open system using the midpoint rule.

At each midpoint $t_\ell^*=(\ell+1/2)\tau$, we scale
the input and output signals by $\sqrt{\tau}$ so that
their Euclidean norms coincide with the corresponding
discrete $L^2$ norms. For piecewise continuous data we
apply this construction on each continuity interval
as in \cref{sec:open}.
Using $u$ and $v$ to denote the resulting arrays,
we obtain a linear mapping
\[
 \bmat{x_T\\v}=\mathcal K\bmat{x_0\\u}.
\]
Our choice of the midpoint rule is motivated by its
ability to preserve the energy inequality
\eqref{eq:passive-intro} under discretization.
As we show in \cref{sec:open}, summing the discrete
energy inequalities over all time steps gives
\[
 \norm{x_T}^2+\norm v^2
 \leq \norm{x_0}^2+\norm u^2.
\]
Consequently, the open system defines a known
contraction $\mathcal K$.

We allow multiple input and output channels, which
we call \emph{ports}. Each port is associated with
an oracle $\mathcal F_j(t)$, so that the continuous
feedback operator takes the form
\[
 \mathcal F(t)=\bigoplus_j\mathcal F_j(t).
\]
After time discretization, the corresponding operator
for port $j$ is
\[
 F_j=\sum_{\ell=0}^{M-1}
 \ket\ell\bra\ell\otimes\mathcal F_j(t_\ell^*),
\]
where $M$ is the number of time intervals and $t_\ell^*$
is the midpoint of the $\ell$th interval.
The time-indexed oracle acts coherently on all these
time labels.

\subsection{A generating function for oracle passages}
We now introduce an auxiliary complex variable $z$
to keep track of the passages through the oracles.
Following Low~\cite[Eq.~(1.6)]{mqsp}, we assign a
positive integer delay $r_j$ to each port and consider
the parameterized feedback system
\begin{equation}\label{eq:feedback}
 \bmat{x_T\\v}=\mathcal K\bmat{x_0\\u},\qquad
 u=Z(z)v,\qquad
 Z(z)=\bigoplus_j z^{r_j}F_j,
 \quad r_j\in\mathbb N_{>0}.
\end{equation}
At $z=1$, we recover the original discretized feedback
law. Each passage through port $j$ contributes a factor
$z^{r_j}$, allowing us to count the oracle passages
with different weights.
These delays refer to the execution of the quantum
algorithm and are independent of the physical time
discretization. In the terminology of Low~\cite[Eq.~(1.6)]{mqsp},
this corresponds to restricting the multivariate
transfer function to the curve $z_j=z^{r_j}$.

Writing $\mathcal K=(K_{ij})_{1\leq i,j\leq2}$,
we have
\[
 \begin{aligned}
 x_T&=K_{11}x_0+K_{12}Z(z)v,\\
 v&=K_{21}x_0+K_{22}Z(z)v.
 \end{aligned}
\]
For $|z|<1$, the contractivity of $\mathcal K$ and
the feedback operators gives
\[
 \norm{K_{22}Z(z)}\leq\norm{Z(z)}\leq |z|<1.
\]
We can therefore eliminate the internal signals by
taking a Schur complement and obtain
$x_T=G_\tau(z)x_0$, where
\begin{equation}\label{eq:feedbackseries}
 \begin{aligned}
 G_\tau(z)
 &=K_{11}+K_{12}Z(z)
       (I-K_{22}Z(z))^{-1}K_{21}
 =\sum_{k\geq0}G_kz^k.
 \end{aligned}
\end{equation}
We refer to $G_\tau(z)$ as the transfer function
of the feedback system.

To identify the coefficients $G_k$, we expand the
inverse in a Neumann series,
\[
 \begin{aligned}
 G_\tau(z)
 ={}&K_{11}+K_{12}ZK_{21}
 +K_{12}ZK_{22}ZK_{21}
 +K_{12}ZK_{22}ZK_{22}ZK_{21}
 +\cdots.
 \end{aligned}
\]
For unit delays, $r_j=1$, let
$F=\bigoplus_jF_j$. Then $Z(z)=zF$, and the
coefficients are given explicitly by
\begin{equation}\label{eq:feedback-coefficients}
 G_0=K_{11},\qquad
 G_k=K_{12}F(K_{22}F)^{k-1}K_{21},
 \qquad k\geq1.
\end{equation}
Thus $G_0$ describes propagation without visiting
an oracle, while $G_k$ describes propagation with
exactly $k$ oracle passages, interspersed with known
open-system propagation.

For general delays, let $\widehat F_j$ denote the
extension of $F_j$ by zero to the remaining ports,
so that
\[
 Z(z)=\sum_j z^{r_j}\widehat F_j.
\]
The coefficient $G_k$ is then obtained by collecting
all ordered paths with total delay $k$,
\begin{equation}\label{eq:weighted-paths}
 G_k=
 \sum_{m=1}^k
 \sum_{\substack{j_1,\ldots,j_m\\
                  r_{j_1}+\cdots+r_{j_m}=k}}
 K_{12}\widehat F_{j_m}K_{22}
 \widehat F_{j_{m-1}}K_{22}
 \cdots K_{22}\widehat F_{j_1}K_{21},
 \qquad k\geq1,
\end{equation}
where the term for $m=1$ is
$K_{12}\widehat F_{j_1}K_{21}$.
Each path consists of $m$ oracle passages interspersed
with $m-1$ applications of the known propagation
operator $K_{22}$.
In particular, the ordering of the oracle passages
is preserved, which allows us to treat noncommuting
operators.

Finally, since $\norm u\leq\norm v$ for $|z|\leq1$,
passivity of the extended system implies
\[
 \norm{G_\tau(z)}\leq1,\qquad |z|<1.
\]
We design the feedback ports so that the transfer
function extends to $z=1$ and $G_\tau(1)$ recovers
the midpoint discretization of the desired evolution.
Our remaining task is to construct a quantum circuit
that approximates this boundary value using a finite
number of oracle passages.

\subsection{From moment-matching dilations to oracle passages}\label{sec:moments}

The expansion \eqref{eq:feedbackseries} suggests a connection
to our earlier work on moment-matching unitary dilations.
In~\cite[Theorem~2]{dil}, we introduced an auxiliary operator
$F$, an input state $|r)$ and a readout functional $(\ell|$.
With our sign convention, the enlarged generator and the
moment conditions are
\begin{equation}\label{eq:li}
 -\ii I\otimes H(t)-F\otimes K(t),\qquad
 F^\dagger=-F,\qquad
 (\ell|F^k|r)=1\quad(k\ge0).
\end{equation}
The skew-Hermitian property of $F$ ensures that the enlarged
evolution is unitary, while the moment conditions recover
each time-ordered product containing $k$ factors of $K$
in the Dyson expansion with its correct coefficient.

A different choice of moments leads to the Gaussian
dilation~\cite{wuLiStokes,qianLiDiffusion}, in which a
self-adjoint auxiliary operator $F_{\rm G}$ satisfies
\[
 \bra{\ell}F_{\rm G}^{2k+1}\ket r=0,\qquad
 \bra{\ell}F_{\rm G}^{2k}\ket r=\frac{(2k)!}{k!},
 \qquad k\ge0.
\]
These moments allow us to recover the heat semigroup
$\ee^{-tD^2}$ from the unitary evolution
$\ee^{-\ii\sqrt{t}F_{\rm G}\otimes D}$ for a Hermitian
operator $D$. The same Gaussian integral underlies the
Hubbard--Stratonovich construction of Chowdhury and Somma
for Gibbs sampling~\cite[Eqs.~(24)--(25)]{chowdhurySomma}.

Both constructions illustrate a common principle.
We choose the auxiliary dynamics to facilitate quantum
simulation and impose moment conditions to recover the
coefficients of the desired operator expansion.
Can we apply the same principle directly to the number
of oracle passages?

\paragraph{A dilation for oracle passages.}
We now apply this principle to the Neumann expansion of
the Schur complement in \eqref{eq:feedbackseries}.
We introduce an auxiliary Hilbert space $\mathcal H_a$
and a contraction $S$ on $\mathcal H_a$.
We lift the feedback system in \eqref{eq:feedback}
by replacing each port operator according to
\[
 z^{r_j}F_j
 \quad\longrightarrow\quad
 z^{r_j}S^{r_j}\otimes F_j,
\]
while extending the known open propagation by the
identity on $\mathcal H_a$.

Consider a path in \eqref{eq:weighted-paths} that visits
the oracles in the order $j_1,\ldots,j_m$.
Its contribution acquires the auxiliary factor
\[
 S^{r_{j_m}}\cdots S^{r_{j_1}}
 =S^{r_{j_1}+\cdots+r_{j_m}}.
\]
Thus, all paths with the same total delay $k$ acquire
the same auxiliary factor $S^k$, while preserving the
ordering of the physical operators.
Collecting these contributions gives the enlarged, but much simpler, 
transfer function
\begin{equation}\label{eq:lifted-transfer}
 \mathcal G_{\tau,S}(z)
 =\sum_{k\ge0}z^k S^k\otimes G_k.
\end{equation}

What have we gained from this dilation?
The original feedback system allows arbitrarily many
passages through the oracles. By choosing $S$ to be
nilpotent, with $S^{n+1}=0$, we obtain a finite expansion
\[
 \mathcal G_{\tau,S}(1)
 =\sum_{k=0}^n S^k\otimes G_k.
\]
In particular, choosing $S$ to be a truncated shift,
as in Low's delayed Toeplitz construction~\cite{mqsp},
introduces a causal ordering of the oracle passages.
Each passage advances the auxiliary clock, allowing us
to implement the enlarged system in a finite number
of rounds.

It remains to recover the desired contributions to
the original transfer function.
To this end, we seek two normalized auxiliary states
$\ket p$ and $\ket u$ and a normalization factor
$\nu_{\rm clk}\ge1$. Preparing $\ket p$ and reading out against
$\bra u$ assigns to each coefficient $G_k$ the weight
$\nu_{\rm clk}\bra u S^k\ket p$ after rescaling.
We therefore seek to make these moments equal to one
through a prescribed order.
The following lemma formalizes this moment-matching
principle.

\begin{lemma}[Moment matching for feedback]
\label[lemma]{lem:feedback-moments}
Let $S$ be a contraction and let $\ket p$ and $\ket u$
be normalized auxiliary states satisfying
\begin{equation}\label{eq:general-moment}
 \nu_{\rm clk}\bra u S^k\ket p=1,\qquad 0\le k\le d,
\end{equation}
for some $\nu_{\rm clk}\ge1$ and integer $d\ge0$.
Then, for any operator-valued polynomial
$G(z)=\sum_{k=0}^d G_kz^k$,
\[
 \nu_{\rm clk}(\bra u\otimes I)
 \left(\sum_{k=0}^d S^k\otimes G_k\right)
 (\ket p\otimes I)=G(1).
\]
If the moment conditions hold for all $k\ge0$, then
the enlarged transfer function in
\eqref{eq:lifted-transfer} satisfies
\begin{equation}\label{eq:exact-feedback-dilation}
 \nu_{\rm clk}(\bra u\otimes I)\mathcal G_{\tau,S}(z)
 (\ket p\otimes I)=G_\tau(z),
 \qquad |z|<1.
\end{equation}
In particular, if $G_\tau$ extends continuously to
$z=1$, then
\[
 G_\tau(1)=\lim_{r\uparrow1}
 \nu_{\rm clk}(\bra u\otimes I)\mathcal G_{\tau,S}(r)
 (\ket p\otimes I).
\]
\end{lemma}

\begin{proof}
Taking the auxiliary matrix element in
\eqref{eq:lifted-transfer} gives
\[
 \nu_{\rm clk}(\bra u\otimes I)\mathcal G_{\tau,S}(z)
 (\ket p\otimes I)
 =\sum_{k\ge0}
 z^k\bigl(\nu_{\rm clk}\bra u S^k\ket p\bigr)G_k.
\]
The series converges absolutely for $|z|<1$ by
contractivity. The moment conditions reproduce the
corresponding coefficients term by term.
For a polynomial of degree at most $d$, the sum is
finite and can be evaluated directly at $z=1$.
The all-order result follows by taking the radial limit.
\end{proof}

The moment conditions \eqref{eq:general-moment} leave
freedom in the choice of the triplet $(S,\ket p,\ket u)$.
As in the original dilation~\cite{dil}, we can also
construct an exact realization using a generalized
auxiliary state.
For example, consider the unilateral shift on
$\ell^2(\mathbb N_0)$ and choose
\[
 S\ket k=\ket{k+1},\qquad
 \ket p=\ket0,\qquad
 (u|=\sum_{h\ge0}\bra h.
\]
Then
\[
 (u|S^k\ket p=1,\qquad k\ge0.
\]
The generalized readout is well defined on absolutely
summable sequences and recovers the transfer function
exactly throughout the open unit disk.

For a quantum circuit we need a finite-dimensional triplet
with normalized states and bounded $\nu_{\rm clk}$. We first construct
such a triplet. We then use analytic continuation to determine
how many moments suffice to approximate $G_\tau(1)$.

\subsection{A finite quantum clock}\label{sec:finite-clock}
We now implement \eqref{eq:lifted-transfer} using Low's
delayed Toeplitz lift~\cite[Theorems~2.2--2.3, Lemmas~3.5--3.6]{mqsp}.
We choose $S=\sh$ to be the truncated shift on the
clock labels $0,\ldots,n$,
\[
 \sh\ket k=\ket{k+1}\quad(0\le k<n),\qquad
 \sh\ket n=0.
\]
A signal leaving port $j$ at round $k$ is passed through
$F_j$ and returned at round $k+r_j$.
Starting with empty port inputs, the circuit implements
the block
\[
 \sum_{k=0}^n\sh^k\otimes G_k
\]
in $n+1$ rounds of open propagation.
Each round processes the entire array of physical time
samples.

To construct the auxiliary states, let
$P(z)=\sum_h p_h z^h$ be a polynomial of
degree at most $n$, with $p_h\ge0$ and $P(1)=1$.
We prepare
\[
 \clockket=\frac{1}{\norm p_2}
 \sum_{h=0}^n p_h\ket h,\qquad
 \ud=\frac{1}{\sqrt{n+1}}\sum_{h=0}^n\ket h,
\]
as the input and readout states, respectively.
A direct calculation gives
\begin{equation}\label{eq:moment}
 \sqrt{n+1}\,\norm p_2
 \bra{u_n}\sh^k\clockket
 =\sum_{h=0}^{n-k}p_h
 =1,\qquad 0\le k\le n-\deg P.
\end{equation}
Thus the moment conditions \eqref{eq:general-moment}
hold through order $n-\deg P$, with normalization
$\nu_{\rm clk}=\sqrt{n+1}\,\norm p_2$.
All paths up to this delay are reproduced exactly.
Longer paths receive progressively smaller weights.

For time-dependent Hamiltonians, both discrete clocks
\cite{watkinsClock,liWangClock} and the continuous
Sambe--Howland clock~\cite{caoClock} represent physical time.
Our clock counts the total delay in \eqref{eq:weighted-paths}.
We can thus refine the physical grid at fixed clock length
(Appendix~\ref{sec:examples}).

\paragraph{Why the choice of feedback matters.}
The finite clock construction raises a fundamental
question. How long must the clock be to approximate
the desired evolution to a prescribed accuracy?

To illustrate the difficulty, consider the purely
dissipative evolution
$\dot x=-\beta(I-B)x$ with constant $B$.
Introducing a factor $z$ for each application of $B$
gives the generating function
\[
 G(z)=\ee^{-b(I-zB)}
 =\ee^{-b}\sum_{k\ge0}\frac{(bz)^k}{k!}B^k.
\]
Consider a conserved mode $x$ satisfying $Bx=x$.
Although $G(1)x=x$, the coefficients of the expansion
on this mode follow a Poisson distribution with mean
$b$. Since the finite clock retains only contributions
with $k\le n$, even at fixed accuracy this representation
requires a clock length $n=\Omega(b)$.
We therefore gain no advantage over a simulation whose
cost grows linearly with the dissipative scale.

Our key observation is that the feedback representation
of a given dynamical system is not unique.
Different feedback systems can yield the same physical
propagator at $z=1$ while producing substantially
different expansions in $z$.
This freedom allows us to design the feedback system
so as to reduce the number of oracle passages required
for an accurate approximation.

In the next section, we relate the required clock
length to the analytic properties of the generating
function. We then use this relationship to guide the
design of the feedback systems for our two problems.

\section{Simultaneous query bounds and circuit construction}
\label{sec:main}

We now apply the feedback and dilation framework developed
in \cref{sec:framework} to the two evolution problems
introduced in \cref{sec:problem}.
To treat both problems within a common framework, we consider
a more general evolution that incorporates coherent transport,
direct dissipation and coupling to a decaying sector.

On $\cH=\cD\oplus\cE$, let $\pd$ and $\pe$ denote the
projections onto the two sectors, and define
\[
 H_V=\begin{pmatrix}
 0 & V^\dagger\\ V & 0
 \end{pmatrix},
 \qquad V=\omega\sqrt\Gamma\,R.
\]
Combining \eqref{eq:two} and \eqref{eq:memory}, we consider
\begin{equation}\label{eq:Mstar}
 \dot x=-\mgen x,\qquad
 \mgen=\ii H_f+(0\oplus\Gamma)
       +\ii\alpha A+\beta(I-B)+\ii H_V .
\end{equation}
Here the Hermitian drift $H_f$ and the decay operator
$\Gamma\succeq0$ are known.
The operators $A,B,R$ satisfy the assumptions of
\cref{prob:two,prob:memory}, with $A$ and $B$ allowed
to act on the entire space $\cH$.
All operators may depend on time and need not commute.
We denote by $W(t)$ the propagator of \eqref{eq:Mstar}
from time zero to $t$.

We recover \cref{prob:two} by taking $\cE=\{0\}$
and $H_f=\omega=0$, and \cref{prob:memory} by taking
$\alpha=\beta=0$ and $H_f=H_D\oplus H_E$.

Following \eqref{eq:feedback}, we introduce three
feedback ports associated with the operators
$A$, $B$ and $V$, respectively, and assign to them
positive integer delays $r_A$, $r_B$ and $r_V$.
The coupling port accesses $V$ through the oracle
for $R$.
By \eqref{eq:weighted-paths}, a path involving
$m_A$, $m_B$ and $m_V$ passages through the respective
ports advances the clock by
\[
 k=r_A m_A+r_B m_B+r_V m_V.
\]
The freedom to choose these delays independently
will allow us to control the query complexity of
each oracle separately.

\paragraph{Oracle access and accuracy.}
We assume that the three operators $A(t)$, $B(t)$
and $R(t)$ are supplied through exact block encodings
with unit normalization and coherent access to the
time index. Each controlled application of an oracle
or its adjoint counts as one query.

Our goal is to construct a unitary $U$ satisfying
\[
 \norm{\nu J_{\rm out}^\dagger UJ_{\rm in}-W(T)}
 \le\eps,
\]
where $J_{\rm in}$ and $J_{\rm out}$ are known
isometries embedding the physical input and output
spaces into the enlarged circuit space.
Here $\nu$ denotes the normalization of the resulting
block encoding. We first allow an oracle-independent
normalization $1\le\nu\le2$ and subsequently show
in \cref{sec:record} how to achieve $\nu=1$ without
increasing the asymptotic query complexity.

For the time discretization, we assume known coefficient
bounds and a modulus of continuity $\Omega$ for $\mgen$
on each of finitely many known intervals.
We use a uniform grid on each such interval and denote
the largest step size by $\tau$.

For the scales $a,b,\mu$ and log precision $L$ introduced in
\cref{sec:problem}, we use two degree functions. For $u>0$ define
\begin{equation}\label{eq:degrees}
 d_{\HH}(u)=1+u+\frac{L}{\log(\ee+L/u)},\qquad
 d_{\Di}(u)=1+\sqrt{uL}+\frac{L}{\log(\ee+L/u)} .
\end{equation}
We set $d_{\HH}(0)=d_{\Di}(0)=0$. For coherent evolution alone,
$d_{\HH}$ recovers the bounds of Gily\'en et al.~\cite[Corollary~60]{qsvt}
for constant Hamiltonians and of Chen et al.~\cite{chenTime}
for Lipschitz time dependence. For loss alone, $d_{\Di}$ recovers the precision
crossover of Gao and Ji~\cite[Theorem~6.11]{free}. We now attain
these costs simultaneously.

\begin{theorem}[Separate query counts]\label{thm:main}
A single circuit block encodes $W(T)$ in \eqref{eq:Mstar} to absolute
error $\eps$ with simultaneous query counts
\begin{equation}\label{eq:costs}
 Q_A=O(d_{\HH}(a)),\qquad Q_B=O(d_{\Di}(b)),\qquad
 Q_R=O(d_{\Di}(\mu)).
\end{equation}
The normalization can be one, or at most two without amplification.
For each scale at least one there is a fixed choice of the other
signals, known to the algorithm, for which the corresponding bound
is worst-case optimal. This includes loss supplied through its principal
square root. The coupling lower bound allows the known decay rate to
vary with accuracy.
\end{theorem}

The gate bound \eqref{eq:gatecost} in Appendix~\ref{sec:gates} assumes
a fixed number of dyadic grids, constant scales and $\Gamma$, and
efficient basis changes and arithmetic. For nonzero drift we also
assume an accessible sector-preserving drift propagator commuting
with $0\oplus\Gamma$ and use the grid in the interaction picture.

For $a+b+\mu\ge1$, the optimal worst-case total query count is
\begin{equation}\label{eq:total}
 \Theta\!\left(1+a+\sqrt{(b+\mu)L}
       +\frac{L}{\log(\ee+L/(a+b+\mu))}\right).
\end{equation}
The three bounds in \eqref{eq:costs} sum to within a constant factor
of their maximum. Since $\max\{a,b,\mu\}\ge1/3$, the lower bounds
in Appendix~\ref{sec:scalar} suffice for \eqref{eq:total}.
For prescribed $\Gamma=\gamma I$, \cref{thm:fixed} sharpens the
coupling bound.

For the upper bound in \cref{thm:main}, we relate the query counts
to the growth of the transfer function, choose the ports and delays
in \cref{sec:ports} and complete the proof in \cref{cor:unit}.

\subsection{Passive ports and the midpoint rule}\label{sec:open}

In \cref{sec:framework}, we derived the transfer function
$G_\tau(z)$ by eliminating the feedback variables over
the entire time grid. We now derive an equivalent
representation by eliminating these variables one time
step at a time. This representation will allow us to
analyze the growth of $G_\tau(z)$ and determine the
required clock length.

Throughout this section, we use $j\in\{A,B,V\}$ to index
the feedback ports, $\ell=0,\ldots,M-1$ to index the
physical time steps, and $k=0,\ldots,n$ to label the
auxiliary clock. Each passage through port $j$ advances
the clock by $r_j$ while processing all physical time
labels coherently.

\paragraph{A basic passive port.}
For each port $j$, let $\mathcal H_j$ denote its signal
space and let $S_j(t):\cH\to\mathcal H_j$ be a known
coupling operator. We introduce the following basic
port as a building block for our feedback constructions,
\begin{equation}\label{eq:standard}
 \dot x\big|_j=-S_j^\dagger S_jx+\sqrt2 S_j^\dagger u_j,
 \qquad
 v_j=\sqrt2 S_jx-u_j .
\end{equation}
Expanding the squared norm of $v_j$ gives
\[
 2\Rea\langle x,\dot x\big|_j\rangle
 =\norm{u_j}^2-\norm{v_j}^2.
\]
Thus, each port satisfies the passivity condition
\eqref{eq:passive-intro} with equality.
We sum the port contributions to $\dot x$ and include
the known drift and the physical decay exactly once.

Following \eqref{eq:feedback}, write
$F=\mathcal F_j(t)$ and $\zeta=z^{r_j}$.
Closing the port through $u_j=\zeta Fv_j$ gives
$(I+\zeta F)v_j=\sqrt2 S_jx$.
Eliminating the auxiliary signals yields
$\dot x|_j=-M_j(\zeta)x$, where
\begin{equation}\label{eq:cayley}
 M_j(\zeta)=S_j^\dagger(I-\zeta F)(I+\zeta F)^{-1}S_j .
\end{equation}
This Cayley transform provides a convenient way to
design the effective generator through the choice
of $S_j$ and $F$.

\paragraph{Preserving passivity under discretization.}
We now apply the midpoint rule to the general extended
system \eqref{eq:open-continuous}.
Let $x_\ell$ denote the numerical solution at time $t_\ell$
and write
\[
 \Delta_\ell=t_{\ell+1}-t_\ell,\qquad
 y_\ell=\frac{x_{\ell+1}+x_\ell}{2}.
\]
For a uniform grid, $\Delta_\ell=\tau$.
Let $u_\ell=\bigoplus_j u_{j,\ell}$ and
$v_\ell=\bigoplus_j v_{j,\ell}$ collect the port
signals at the $\ell$th midpoint, scaled by
$\sqrt{\Delta_\ell}$ as in \cref{sec:framework}.
The midpoint rule gives
\begin{equation}\label{eq:mid}
 \begin{aligned}
 x_{\ell+1}-x_\ell
 &=\Delta_\ell G_{\rm op}y_\ell
   +\sqrt{\Delta_\ell}\,Cu_\ell,\\
 v_\ell&=\sqrt{\Delta_\ell}\,Dy_\ell+Eu_\ell,
 \end{aligned}
\end{equation}
where all operators are evaluated at
$t_\ell^*=(t_\ell+t_{\ell+1})/2$.
By \eqref{eq:passive-intro} with zero input,
$\Herm G_{\rm op}\preceq0$, so the step is well defined.
Here $\Herm X=(X+X^\dagger)/2$.

Using the identity
\[
 2\Rea\langle y_\ell,x_{\ell+1}-x_\ell\rangle
 =\norm{x_{\ell+1}}^2-\norm{x_\ell}^2
\]
and applying \eqref{eq:passive-intro} at
$(y_\ell,u_\ell/\sqrt{\Delta_\ell})$, we obtain
\begin{equation}\label{eq:passive}
 \norm{x_{\ell+1}}^2+\norm{v_\ell}^2
 \le\norm{x_\ell}^2+\norm{u_\ell}^2 .
\end{equation}
Summing over all time steps proves the contractivity
of $\Uopen$ in \eqref{eq:feedback}.
We retain complementary outputs for its unitary
implementation.

\paragraph{A propagator representation of the transfer function.}
Since the feedback acts separately at each physical
time, we can impose
\[
 u_{j,\ell}=z^{r_j}\mathcal F_j(t_\ell^*)v_{j,\ell}
\]
and eliminate the port signals in \eqref{eq:mid}.
Denoting the resulting closed generator by
$-\mathcal M(t,z)$ and writing
$\mathcal M_\ell(z)=\mathcal M(t_\ell^*,z)$, we obtain
\[
 x_{\ell+1}-x_\ell
 =-\Delta_\ell\mathcal M_\ell(z)y_\ell.
\]
Solving for $x_{\ell+1}=P_\ell(z)x_\ell$ gives
\begin{equation}\label{eq:step}
 P_\ell(z)=
 \left(I+\frac{\Delta_\ell}{2}\mathcal M_\ell(z)\right)^{-1}
 \left(I-\frac{\Delta_\ell}{2}\mathcal M_\ell(z)\right).
\end{equation}
Consequently, the transfer function in
\eqref{eq:feedbackseries} admits the equivalent
representation
\begin{equation}\label{eq:transfer-product}
 G_\tau(z)=P_{M-1}(z)\cdots P_1(z)P_0(z),
 \qquad |z|<1.
\end{equation}

We design the feedback ports so that
$\mathcal M(t,1)=\mgen(t)$.
The product \eqref{eq:transfer-product} then extends
to $z=1$ and gives the midpoint approximation to
$W(T)$.
For $K_*\ge\sup_t\norm{\mgen(t)}$ and $\tau K_*\le1$,
we have
\begin{equation}\label{eq:griderr}
 \norm{G_\tau(1)-W(T)}
 \le T\Omega(\tau)+O(T\tau^2 K_*^3).
\end{equation}
Indeed, variation of constants bounds the local error
from freezing the generator at the midpoint by
$\Delta_\ell\Omega(\Delta_\ell)$.
The step \eqref{eq:step} agrees with the frozen
exponential through second order, with local error
$O((\Delta_\ell K_*)^3)$.
Since both propagators are contractions at $z=1$,
telescoping gives \eqref{eq:griderr} for every prefix.

We can therefore make the discretization error
arbitrarily small by refining the physical time grid.
We next use \eqref{eq:transfer-product} to determine
how long the auxiliary clock must be to achieve the
desired accuracy.
\subsection{From analytic continuation to query complexity}
\label{sec:clock}

Given a feedback realization and a prescribed set of
delays $r_j$, how many clock rounds are needed to
approximate $G_\tau(1)$ to accuracy $\eps$?

Recall that passivity guarantees
$\norm{G_\tau(z)}\le1$ for $|z|<1$.
Since our target lies on the boundary of the unit disk,
we examine the analytic continuation of $G_\tau(z)$
beyond this disk. We consider two cases, depending on
whether the continuation is available in a neighborhood
of $z=1$ or throughout a larger disk centered at the origin.

The following lemma translates a bound on the growth
of the closed evolution into a query complexity estimate.
We will use it in \cref{sec:ports} to guide the design
of the feedback ports and the choice of individual delays.

\begin{lemma}[From analytic continuation to query complexity]
\label[lemma]{lem:clock}
Suppose that the feedback ports in \eqref{eq:feedback}
give the closed generator $-\mathcal M(t,z)$ in
\eqref{eq:step}, with $\mathcal M(t,1)=\mgen(t)$.
Assume that $\mathcal M(t,z)$ is analytic in $z$ on
a closed disk $\disk$ specified below and satisfies
\[
 \Herm\mathcal M(t,z)\succeq-\chi I,
 \qquad t\in[0,T],\quad z\in\disk,
\]
where $\chi\ge0$ and $\tau\chi\le1/2$.

Then the numerical propagators up to any intermediate
time $t_m$,
\[
 G_{\tau,m}(z)=P_{m-1}(z)\cdots P_1(z)P_0(z),
 \qquad 1\le m\le M,
\]
are analytic on $\disk$ and satisfy
\[
 \norm{G_{\tau,m}(z)}
 \le\ee^{2t_m\chi}\le\ee^{2T\chi}.
\]

Moreover, there exists a quantum algorithm that
constructs a block encoding of $G_\tau(1)$ with
error $\eps$ and normalization at most $\sqrt2$,
using $n+1$ applications of the known 
map $\Uopen$ in \eqref{eq:feedback} and at most
$\lceil(n+1)/r_j\rceil$ controlled applications of
each oracle $F_j$, where
\begin{equation}\label{eq:rounds}
\begin{array}{lll}
 \disk=\{|z-1|\le\rho\}, & 0<\rho\le1/16,
 & n=O((L+T\chi)/\rho),\\[3pt]
 \disk=\{|z|\le R_0\}, & R_0\ge1+c_0,
 & n=O(1+(L+T\chi)/\log R_0).
\end{array}
\end{equation}
Here $c_0>0$ is a fixed constant.
\end{lemma}

To explain the connection with moment matching,
recall the finite clock construction in
\cref{sec:finite-clock}.
Combining \eqref{eq:lifted-transfer} and
\eqref{eq:moment}, we obtain the rescaled block
\begin{equation}\label{eq:readout}
 Y_n=[z^n]\frac{P(z)G_\tau(z)}{1-z}
 =\sum_{k=0}^n G_k\sum_{h=0}^{n-k}p_h,
 \qquad
 \nu_{\rm clk}=\sqrt{n+1}\norm p_2.
\end{equation}
We choose the polynomial $P$ so that $Y_n$
approximates $G_\tau(1)$ while keeping
$\nu_{\rm clk}$ bounded.
For the larger disk centered at the origin, Cauchy's
estimate controls the tail of the power series.
When only a local continuation near $z=1$ is available,
we use a smoothed window to suppress contributions
away from this point.

Each clock round applies $\Uopen$ to the entire
array of physical time samples.
A delay $r_j$ allows us to process $r_j$ consecutive
outputs of port $j$ coherently in a single application
of $F_j$, since all these outputs are available before
the first one returns.
This gives the individual query count
$O(1+n/r_j)$.

We give the proof and the corresponding circuit
construction in Appendix~\ref{sec:clock-proof}
and \cref{fig:feedback}.
An important consequence is that we can refine the
physical time grid to reduce the discretization error
in \eqref{eq:griderr} without increasing the number
of oracle queries, as illustrated in
Appendix~\ref{sec:examples}.

\section{Feedback design and query optimization}
\label{sec:ports}

To prove \cref{thm:main}, we design the generator in
\eqref{eq:transfer-product} one port at a time. Write
\begin{equation}\label{eq:gen}
 \mathcal M(t,z)=\ii H_f+M_A(\zeta_A)+M_B(\zeta_B)+M_V(\zeta_V),
 \qquad \zeta_j=z^{r_j}.
\end{equation}
At $z=1$ we require $M_A(1)=\ii\alpha A$, $M_B(1)=\beta(I-B)$
and $M_V(1)=(0\oplus\Gamma)+\ii H_V$ to recover \eqref{eq:Mstar}.
We keep the decay in $M_V$ even when $\omega=0$.

By \cref{lem:clock} we must also control growth on a common disk.
We give each port two realizations. The \emph{balanced} one controls
growth near one. The \emph{polynomial} one has no poles, allowing
long delays even when $z^{r_j}$ moves far from one. In \cref{sec:delay}
we choose the realization and delay for each port according to its scale.

\paragraph{From blocks to feedback operators.}
Fix a time and write $\zeta=\zeta_j$ for the current port. We use
reflections $\RR,\WB$ and a unitary $O$ with
$J_A^\dagger\RR J_A=A$, $J_B^\dagger\WB J_B=B$ and
$J_E^\dagger OJ_D=R$ for known isometries.
For a Hermitian block of $U$, align the embeddings and compress
$\left(\begin{smallmatrix}0&U^\dagger\\U&0\end{smallmatrix}\right)$
on a $\ket{+}$ ancilla. For $R$ we retain the full unitary $O$.
Each reflection or sector exchange costs at most two controlled calls.

For the basic port, \eqref{eq:cayley} reads
$M_j(\zeta)=S_j^\dagger\Phi(\zeta\mathcal F_j)S_j$, where
$\Phi(F)=(I-F)(I+F)^{-1}$. On the two eigenspaces of a reflection $W$,
we find
\begin{equation}\label{eq:appendix-cayley}
 \Phi(-\ii W)=\ii W,\qquad
 \Phi\left(\frac{I+cW}{1+c}\right)=\frac{c}{2}(I-W),\qquad c\ge1 .
\end{equation}

\subsection{Coherent transport}
For the balanced port take $S_A=\sqrt\alpha J_A$ and
$\mathcal F_A=-\ii\RR$. Using $\RR^2=I$ in \eqref{eq:cayley}
gives Low's coherent Cayley junction
~\cite[Lemma~5.2, Eqs.~(5.5a) and~(5.34)]{mqsp},
\begin{equation}\label{eq:A}
 M_A^{\rm bal}(\zeta)=\alpha[f(\zeta)I+\ii g(\zeta)A],
 \qquad f(\zeta)=\frac{1-\zeta^2}{1+\zeta^2},\quad
 g(\zeta)=\frac{2\zeta}{1+\zeta^2}.
\end{equation}

To obtain a polynomial, we introduce a small register internal to
the port, separate from the query clock $\sh$. Let $N_m$ advance
its $m$ labels by one and annihilate the last label, and let
$\ket{w_m}$ be their uniform superposition. We take
$S_A=\sqrt\alpha\,\ket{w_4}\otimes J_A$ and
$\mathcal F_A=-\ii N_4\otimes\RR$. Since $N_4^4=0$, the inverse
in \eqref{eq:cayley} is a finite sum. Using
$\bra{w_m}N_m^h\ket{w_m}=(1-h/m)_+$ gives
\begin{equation}\label{eq:Apoly}
 M_A^{\rm pol}(\zeta)=\alpha\left[(1-\zeta^2)I+
 \tfrac{\ii}{2}(3\zeta-\zeta^3)A\right].
\end{equation}
By \eqref{eq:appendix-cayley} and \eqref{eq:Apoly}, both give $M_A(1)=\ii\alpha A$.

\subsection{Direct dissipation}
To reduce growth on the conserved mode in \cref{sec:finite-clock},
we use a partial reflection with adjustable weight $c_B\ge1$. Set
\[
 S_B=\sqrt{2\beta/c_B}\,J_B,\qquad
 \mathcal F_B=\frac{I+c_B\WB}{1+c_B},\qquad
 \eta_B=\frac{c_B-1}{c_B+1}.
\]
The eigenvalues of $\mathcal F_B$ on the two eigenspaces of $\WB$
are $1$ and $-\eta_B$. Applying \eqref{eq:cayley} gives
\begin{equation}\label{eq:B}
 M_B^{\rm bal}(\zeta)=\frac{\beta}{c_B}\left[
 \frac{1-\zeta}{1+\zeta}(I+B)
 +\frac{1+\eta_B\zeta}{1-\eta_B\zeta}(I-B)\right].
\end{equation}
At $\zeta=1$ the second fraction equals $c_B$, giving $M_B(1)=\beta(I-B)$.
On a conserved mode the slope is $-\beta/c_B$. A larger $c_B$
reduces its magnitude but brings the pole of the second fraction
closer to one.

For the polynomial port take $S_B=\sqrt\beta\,\ket{w_2}\otimes J_B$
and $\mathcal F_B=N_2\otimes\WB$. Since $N_2^2=0$, we recover
\begin{equation}\label{eq:Bpoly}
 M_B^{\rm pol}(\zeta)=\beta(I-\zeta B).
\end{equation}
Each realization uses one controlled reflection per port application.

\subsection{Coupling to a decaying sector}
Low uses reciprocal weights on the two sides of a coupling
to balance the contributions of different oracle delays
~\cite[Eqs.~(6.29)--(6.31)]{mqsp}.
Here we exploit this freedom to use the decay on $\cE$
to control growth on $\cD$.
We exchange the sectors by the reflection
$\mathcal O=\left(\begin{smallmatrix}0&O^\dagger\\ O&0\end{smallmatrix}\right)$.
For $c_V\ge1$ take
\[
 S_V=(\omega J_D/\sqrt{c_V})\oplus(\sqrt{c_V}J_E\sqrt\Gamma),
 \qquad \mathcal F_V=-\ii\mathcal O .
\]
The weights cancel in $S_V^\dagger\mathcal O S_V=H_V$.
Adding the known decay to \eqref{eq:cayley} gives
\begin{equation}\label{eq:Vbal}
 M_V^{\rm bal}(\zeta)=(0\oplus\Gamma)+
 f(\zeta)\big[(\omega^2/c_V)I_D\oplus c_V\Gamma\big]+\ii g(\zeta)H_V .
\end{equation}
The term on $\cD$ decreases with $c_V$. On $\cE$ the physical
decay absorbs the extra term as long as $c_V|f(\zeta)|$ is small.

For a polynomial realization we build the decay directly into
the open equations. Writing $u_V=(u_D,u_E)$ and $v_V=(v_D,v_E)$,
we replace \eqref{eq:standard} for this port by
\begin{equation}\label{eq:Vopen}
 \begin{aligned}
  \dot x_D\big|_V&=-\omega^2 x_D+\omega J_D^\dagger u_D,
      &v_D&=\omega J_D x_D,\\
  \dot x_E\big|_V&=-\Gamma x_E-\ii\sqrt\Gamma J_E^\dagger u_E,
      &v_E&=u_E-\ii J_E\sqrt\Gamma x_E .
 \end{aligned}
\end{equation}
Expanding the norms verifies passivity and identifies the unused power,
\begin{equation}\label{eq:deficit}
 \norm{u_V}^2-\norm{v_V}^2-2\Rea\langle x,\dot x|_V\rangle
 =\norm{u_D-\omega J_D x_D}^2+\norm{\sqrt\Gamma x_E}^2 .
\end{equation}
Closing $u_V=\zeta\mathcal O v_V$ gives
\[
 u_E=\zeta\omega OJ_D x_D,\qquad
 u_D=\zeta^2\omega J_Dx_D-\ii\zeta O^\dagger J_E\sqrt\Gamma x_E .
\]
The return uses $O^\dagger O=I$. Compressing after the first
passage would replace this identity by $R^\dagger R$.
Substitution yields
\begin{equation}\label{eq:Vpoly}
 M_V^{\rm pol}(\zeta)=(0\oplus\Gamma)+\omega^2(1-\zeta^2)\pd+\ii\zeta H_V .
\end{equation}
Both realizations give $(0\oplus\Gamma)+\ii H_V$ at one for arbitrary
initial data in $\cD\oplus\cE$.

\subsection{Growth estimates}
We bound each Hermitian part at a fixed time, retaining the positive
terms needed for the loss record in Appendix~\ref{sec:record-proof}.
We can then add the bounds in \eqref{eq:gen} without assuming commutativity.

\begin{lemma}[Growth of the closed generator]\label[lemma]{lem:growth}
Let $(\sigma_A,\sigma_B,\sigma_V)=(\alpha,\beta,\omega^2)$.
For an absolute constant $C_0$, all polynomial ports satisfy
\begin{equation}\label{eq:polybound}
 \Herm M_j^{\rm pol}(\zeta)\succeq-C_0\sigma_j(1+|\zeta|^3)I
 \qquad(\zeta\in\mathbb C).
\end{equation}
The exponent $3$ can be reduced to $1$ for $B$ and $2$ for $V$.
For $|\zeta-1|\le q\le1/16$ the balanced ports satisfy
\begin{equation}\label{eq:localbound}
 \Herm M_A^{\rm bal}(\zeta)\succeq-C_0\alpha q I,\qquad
 \Herm M_j^{\rm bal}(\zeta)\succeq-C_0\sigma_j(q/c_j)I
 \quad(j=B,V,\ c_jq\le1/32).
\end{equation}
\end{lemma}
\begin{proof}
For transport and direct loss, \eqref{eq:polybound} follows from
\eqref{eq:Apoly} and \eqref{eq:Bpoly}. Near one,
$|1+\zeta^2|\ge2-2q-q^2>1$, so
\[
 |f(\zeta)|\le3q,\qquad
 |g(\zeta)-1|=\frac{|\zeta-1|^2}{|1+\zeta^2|}\le q^2 .
\]
Since $\ii A$ is skew-Hermitian, this proves the transport bound.
In \eqref{eq:B} the first fraction has modulus at most $q$.
Since $|\eta_B\zeta|<1$, the second has positive real part.
Thus $0\preceq B\preceq I$ gives \eqref{eq:localbound} while
retaining the positive contribution of $I-B$.

For coupling put $X=\norm{x_D}$ and $Y=\norm{\sqrt\Gamma x_E}$.
The factorization of $V$ gives $|\langle x,H_Vx\rangle|\le2\omega XY$.
For \eqref{eq:Vpoly} we obtain
\[
 \Rea\langle x,M_V^{\rm pol}x\rangle
 \ge Y^2-\omega^2|\zeta|^2X^2-2|\zeta|\omega XY
 \ge \tfrac12Y^2-3\omega^2|\zeta|^2X^2 .
\]
For \eqref{eq:Vbal} the corresponding estimate is
\[
 \Rea\langle x,M_V^{\rm bal}x\rangle
 \ge (1-3c_Vq)Y^2-3(q/c_V)\omega^2X^2-2q^2\omega XY
 \ge \tfrac12Y^2-C_0(q/c_V)\omega^2X^2 .
\]
Indeed $2q^2\omega XY\le Y^2/4+4q^4\omega^2X^2$ and
$c_Vq\le1/32$ implies $q^4\le q/c_V$. Thus both estimates retain
at least half the physical decay.
\end{proof}

For $0<q\le1/32$, choosing $c_j=1/(32q)$ for $j=B,V$ in
\eqref{eq:localbound} makes the growth bound quadratic in $q$.
This yields the square-root dependence on $b$ and $\mu$.

\subsection{Optimal allocation of oracle queries}\label{sec:delay}
Increasing $r_j$ saves queries but makes $z^{r_j}$ vary faster.
To balance these effects on a single clock, write $s_j=T\sigma_j$
and use the target counts $d_j$ from \eqref{eq:degrees},
\[
 (s_A,s_B,s_V)=(a,b,\mu),\qquad
 (d_A,d_B,d_V)=(d_{\HH}(a),d_{\Di}(b),d_{\Di}(\mu)).
\]
By \cref{lem:clock}, port $j$ costs $O(1+n/r_j)$ queries.
If all scales vanish, no queries are needed. Otherwise, for $s_j>0$ choose
\begin{equation}\label{eq:choice}
 D_*=\max_j d_j,\qquad r_j=\lfloor D_*/d_j\rfloor .
\end{equation}
Since $r_j\ge D_*/(2d_j)$, a single clock with $n=O(D_*)$
meets all three budgets. We use the balanced port for $s_j\ge L$ and the
polynomial port for $s_j<L$. For each balanced port $j=B,V$ set
$c_j=\sqrt{s_j/L}$. Fix $\delta=1/256$.

\paragraph{A common disk when $D_*\ge L$.}
Take $|z-1|\le\rho=\delta L/D_*$. Each balanced port has $d_j\ge L$,
so
\begin{equation}\label{eq:qbound}
 q_j=|z^{r_j}-1|\le\exp(r_j\rho)-1\le 2\delta L/d_j.
\end{equation}
For balanced transport $d_A\ge a$ gives $a q_A\le2\delta L$.
For a balanced loss or coupling port, $d_j\ge\sqrt{s_jL}$ gives $c_j q_j\le2\delta$
and $s_j q_j/c_j\le2\delta L$. Thus \eqref{eq:localbound} applies
and the denominators stay nonzero. For each active polynomial port, \eqref{eq:degrees} gives
\[
 |z^{r_j}|\le\exp(\delta L/d_j)\le(\ee+L/s_j)^\delta,\qquad
 s_j(1+|z^{r_j}|^3)=O(L),
\]
since $s_j<L$ and $3\delta<1$. Combining the bounds gives
$T\chi=O(L)$ on the disk. The first line of \eqref{eq:rounds}
therefore yields $n=O(L/\rho)=O(D_*)$.

\paragraph{A larger disk when $D_*<L$.}
Every active port is polynomial. We can now take
$|z|\le R_0=\exp(\delta L/D_*)$. The same polynomial estimate gives
$T\chi=O(L)$ and $R_0\ge\exp(\delta)>1$. The second line of
\eqref{eq:rounds} yields $n=O(1+L/\log R_0)=O(D_*)$.

\paragraph{Query counts and accuracy.}
We refine the grid until $\tau\chi\le1/2$, $\tau K_*\le1$ and
\eqref{eq:griderr} gives error at most $\eps/3$. By \cref{lem:clock},
port $j$ uses $O(1+D_*/r_j)=O(d_j)$ queries, with $V$ querying $R$.
For the endpoint block $B_0$ we take $\nu=\nu_{\rm clk}\le\sqrt2$ and obtain
\[
 \norm{\nu B_0-W(T)}
 \le \nu\norm{B_0-Y_n/\nu}
    +\norm{Y_n-G_\tau(1)}+\norm{G_\tau(1)-W(T)} .
\]
Implementation error $\eps/(3\nu)$ and clock error $\eps/3$ suffice.
This changes $L$ by $O(1)$ and proves \eqref{eq:costs} before amplification.

\section{Recovering the loss record and unit normalization}
\label{sec:record}

The construction in \cref{sec:delay} establishes the query
bounds in \cref{thm:main} with normalization at most $\sqrt2$.
We now show how to achieve unit normalization by retaining
the amplitudes emitted through dissipation.
Together with the endpoint, these amplitudes form an isometry,
allowing us to apply oblivious amplitude amplification
uniformly over all initial states.

\subsection{Joint readout}\label{sec:joint}

We begin with the energy balance of \eqref{eq:Mstar}.
Since the Hamiltonian terms preserve the norm, we have
\begin{equation}\label{eq:energy-balance}
 \frac{\dd}{\dd t}\norm{x(t)}^2
 =-2\beta\langle x,(I-B)x\rangle
  -2\langle x_E,\Gamma x_E\rangle.
\end{equation}
To express both contributions as squared norms, recall
that $B=J_B^\dagger\WB J_B$, where $\WB$ is a Hermitian
reflection. With $\Pi_-=(I-\WB)/2$, we have
$I-B=2J_B^\dagger\Pi_-J_B$.
We therefore introduce the output maps
\begin{equation}\label{eq:emission}
 C_B=2\sqrt\beta\,\Pi_-J_B,\qquad
 C_E x=\sqrt{2\Gamma}\,x_E.
\end{equation}
We call the corresponding output signals the
\emph{loss record}.
Integrating \eqref{eq:energy-balance} shows that the
joint output defines an isometry
\begin{equation}\label{eq:iso}
 \mathcal V x_0=
 \big(x(T),\ C_B(\cdot)x(\cdot),\
 C_E(\cdot)x(\cdot)\big).
\end{equation}

An important feature of the midpoint rule is that it
preserves this isometry exactly.
Indeed, taking the real part of the inner product of
the midpoint equation with $2y_\ell$ gives
\[
 \norm{x_\ell}^2-\norm{x_{\ell+1}}^2
 =\Delta_\ell\left(
 \norm{C_B(t_\ell^*)y_\ell}^2+
 \norm{C_E(t_\ell^*)y_\ell}^2\right).
\]
Summing over all time steps yields the discrete isometry
\begin{equation}\label{eq:gridiso}
 \Vh x_0=
 \left(x_M,\
 \big(\sqrt{\Delta_\ell}\,C_B(t_\ell^*)y_\ell\big)_\ell,\
 \big(\sqrt{\Delta_\ell}\,C_E(t_\ell^*)y_\ell\big)_\ell
 \right).
\end{equation}
Thus $\Vh^\dagger\Vh=I$ for any time grid.
Related one-step constructions appear in
\cite{lind,rootsparse,wangYe}.

To recover the loss record together with the endpoint,
we extend the clock construction in \cref{lem:clock}
to additional output channels.

In particular, suppose that the open map exposes
the required complementary outputs and that each
oracle application can coherently implement
\[
 v_j\longmapsto
 \bmat{F_jv_j\\D_jv_j},
 \qquad
 F_j^\dagger F_j+D_j^\dagger D_j=I.
\]
The second component retains the amplitude lost
through the contraction $F_j$.
We keep these amplitudes at their source clock
labels while returning the first component through
the feedback loop.

The moment-matching construction in
\eqref{eq:readout} applies directly to the resulting
joint transfer function.
If this function is contractive in the unit disk
and admits an analytic continuation to $\disk$
with norm bounded by $\ee^{K_0}$, the clock estimates
in \eqref{eq:rounds} hold with $T\chi$ replaced by
$K_0$.
We verify these properties for the two loss channels
in Appendix~\ref{sec:record-proof}.

\begin{corollary}[Joint readout]
\label[corollary]{cor:record}
On any sufficiently fine resolved grid, the discrete
isometry \eqref{eq:gridiso} admits a block encoding
with error $\eps$, normalization at most two and
query counts \eqref{eq:costs}.

With known piecewise moduli of continuity of the output
factors, the same bounds hold for the continuous
isometry \eqref{eq:iso}. Specifically,
\[
 \norm{I_\tau\nu B_0-\mathcal V}\le\eps,
\]
where $B_0$ is the selected block and $I_\tau$ fixes
the endpoint and maps each time label to its normalized
bin indicator.
\end{corollary}

The key observation is that the loss record is already
available in the complementary outputs of the feedback
circuit. For the polynomial coupling port, the second
term in \eqref{eq:deficit} supplies $1/\sqrt2$ of the
desired amplitude. Attenuating the remaining outputs
by the same factor gives a normalization of at most
$\sqrt2\,\nu_{\rm clk}\le2$.
We complete the proof in Appendix~\ref{sec:record-proof}.

When a physical factorization $K=C^\dagger C$ is
supplied and $\beta>0$, we choose a unitary $U_C$
with $\Pi U_CJ_B=C/\sqrt{2\beta}$.
Taking $\WB=U_C^\dagger(I-2\Pi)U_C$ gives
\begin{equation}\label{eq:physical-channels}
 B=I-K/\beta,\qquad U_CC_B=\sqrt2 C.
\end{equation}
Thus a single additional application of $U_C$
recovers the prescribed physical loss channels.

\subsection{Uniform amplification}\label{sec:amplify}

Since $\Vh$ is an isometry, its block encoding has
the same ideal success amplitude $1/\nu$ for every
unit input. One step of oblivious amplitude amplification
maps $\sin\theta$ to $\sin(3\theta)$~\cite{berryOAA}.
We therefore rescale the success amplitude by $\nu/2$
to obtain $1/2=\sin(\pi/6)$, which a single step
amplifies to one.

\begin{corollary}[Unit normalization]
\label[corollary]{cor:unit}
The propagator in \cref{thm:main} admits a block
encoding with unit normalization and query counts
\eqref{eq:costs}, without any continuity assumption
on the oracle completions.
The same conclusion holds for the joint outputs
under the hypotheses of \cref{cor:record}.
\end{corollary}

\begin{proof}
By \cref{cor:record}, we can choose $B_0$ satisfying
$\norm{\nu B_0-\Vh}\le\eps/16$.
Since $\nu\le2$, an ancilla rotation implements
the rescaled block
\[
 D=\frac{\nu}{2}B_0,\qquad
 \norm{D-D_0}\le\frac{\eps}{32},
 \qquad D_0=\frac12\Vh.
\]
Write $D=QUP$, where $P$ and $Q$ are the known input
and output projections, with embeddings understood.
One step of oblivious amplitude amplification gives
$U_{\rm amp}=-U(I-2P)U^\dagger(I-2Q)U$ and
\begin{equation}\label{eq:amplification}
 QU_{\rm amp}P=3D-4DD^\dagger D
\end{equation}
by the rectangular amplification identity
\cite[Lemma~7.1]{lind}.

Since $\Vh^\dagger\Vh=I$, we have
$3D_0-4D_0D_0^\dagger D_0=\Vh$.
Telescoping the cubic term and using contractivity
therefore gives
\[
 \norm{QU_{\rm amp}P-\Vh}
 \le15\norm{D-D_0}
 \le\frac{15\eps}{32}.
\]
Projecting onto the endpoint and choosing the grid
error in \eqref{eq:griderr} to be at most $\eps/2$
gives the desired approximation to $W(T)$.
For the continuous joint output, we use the corresponding
grid estimate in Appendix~\ref{sec:record-proof}.

The amplification requires only two applications of
$U$ and one of $U^\dagger$, preserving the asymptotic
query bounds. This completes the proof of the upper
bounds in \cref{thm:main}.
\end{proof}

\section{Summary and outlook}\label{sec:outlook}

In this work, we have combined passive quantum feedback
with moment-matching dilations to simulate non-unitary
dynamics. By designing the feedback ports and assigning
different delays to the individual oracles, we attain
their respective optimal query complexities even when
the generators are time dependent and do not commute.

An interesting direction is to extend the feedback
formulation beyond passive systems.
Recent developments in non-unitary dynamics~\cite{huangAnFT,dil} have
demonstrated the possibility of simulating unstable
dynamics over finite time intervals.
The general moment-matching principle in
\cref{lem:feedback-moments} may provide a starting
point for developing more general dilations that
accommodate transient amplification.

\paragraph{Acknowledgment.}
This work  is supported by the National Science
Foundation under Grant No.~DMS-2411120, \emph{Improving quantum speedup
for solving differential equations}.
\paragraph{Disclosure of AI assistance.}
The author provided the initial framework and research
directions. ChatGPT and Codex (OpenAI) were used to
assist with the mathematical analysis, the development
and refinement of proofs, the comparison of methods
and results with existing literature, and the drafting
and revision of the manuscript. The author takes full
responsibility for the content and correctness of the
results presented in this paper.

\space
\begingroup
\small
\raggedright
\let\originalbibliography\thebibliography
\renewcommand{\thebibliography}[1]{\originalbibliography{#1}%
  \setlength{\itemsep}{2pt}\setlength{\parsep}{0pt}}
\bibliographystyle{unsrt}
{\bibliography{references}}
\endgroup
\appendix

\section{Estimates for the finite clock and the loss record}\label{sec:estimates}
We prove the clock estimate in \cref{lem:clock} for a general
transfer function. We then verify the joint readout hypotheses of
\cref{sec:joint} for the two loss channels in (5.2). 

\subsection{Implementation and error of the finite clock}\label{sec:clock-proof}
\begin{proof}[Proof of \cref{lem:clock}]
\emph{Prefix bound.}
Since $\Delta_\ell\chi\le1/2$, the denominator in \eqref{eq:step}
has strictly positive Hermitian part. Taking the inner product
of the closed midpoint equation with $2y_\ell$ gives
\[
 \norm{x_{\ell+1}}^2-\norm{x_\ell}^2
 \le2\Delta_\ell\chi\norm{y_\ell}^2
 \le\Delta_\ell\chi(\norm{x_{\ell+1}}^2+\norm{x_\ell}^2).
\]
For $s=\Delta_\ell\chi\le1/2$ we have
$(1+s)/(1-s)\le1+4s\le\ee^{4s}$. Multiplying the step bounds
in \eqref{eq:transfer-product} and taking square roots gives
$\ee^{2T\chi}$ for every prefix. The product agrees with
\eqref{eq:feedbackseries} on $\disk\cap\{|z|<1\}$ and hence
provides its analytic continuation to $\disk$.

\emph{Clock readout.}
We start with empty ports and inject the amplitudes of
$\clockket$ into successive rounds of $\Uopen$. For the endpoint
or joint transfer $G$, \eqref{eq:lifted-transfer} with $S=\sh$
gives the amplitude $\sum_{h=0}^k p_hG_{k-h}x_0/\norm p_2$ at
clock label $k$. Taking the uniform readout and interchanging the
sums gives \eqref{eq:readout}.

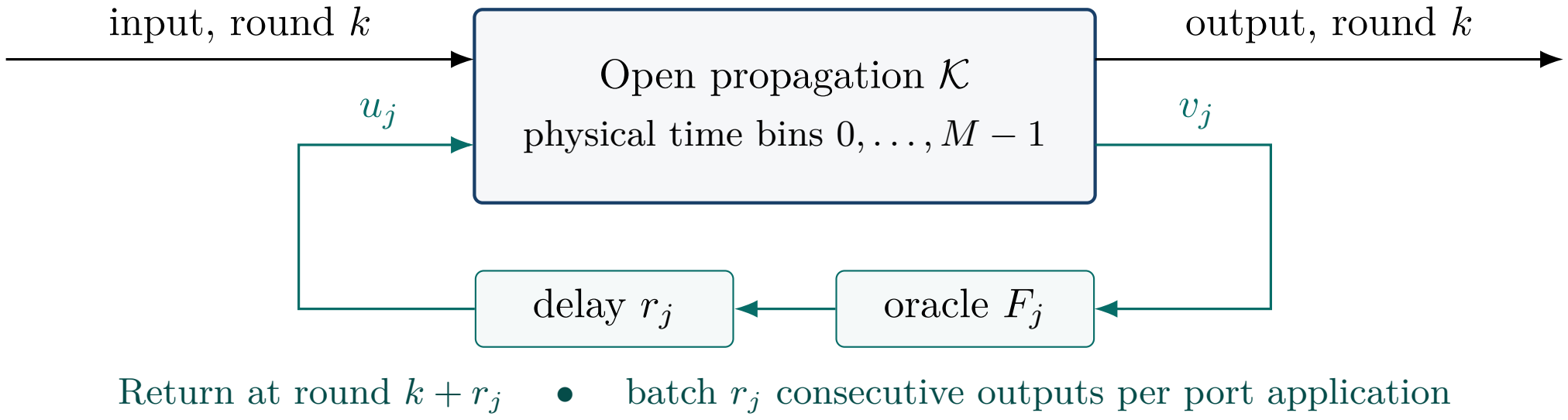
\begin{figure}[!htb]
\centering
\begin{tikzpicture}[x=1cm,y=1cm,>=Latex,font=\small,
 box/.style={draw=navy,fill=navy!4,rounded corners=2pt,thick,align=center},
 sig/.style={draw=teal,fill=teal!4,rounded corners=2pt,align=center,minimum width=2.2cm,minimum height=.65cm},
 path/.style={->,semithick},rpath/.style={->,semithick,teal}]
\node[box,minimum width=5.3cm,minimum height=1.65cm] (U) at (0,0) {Open propagation $\Uopen$\\[2pt]\footnotesize physical time bins $0,\ldots,M-1$};
\draw[path] (-6.65,.4) -- node[above]{input, round $k$} (-2.65,.4);
\draw[path] (2.65,.4) -- node[above]{output, round $k$} (6.65,.4);
\draw[rpath] (2.65,-.33) -- (4.15,-.33) node[pos=.58,above]{$v_j$} |- (2.64,-1.73);
\node[sig] (O) at (1.54,-1.73) {oracle $F_j$};
\node[sig] (D) at (-1.54,-1.73) {delay $r_j$};
\draw[rpath] (O.west) -- (D.east);
\draw[rpath] (D.west) -| (-4.15,-.33) -- node[pos=.46,above]{$u_j$} (-2.65,-.33);
\node[font=\footnotesize,align=center,text=teal!70!black] at (0,-2.47) {Return at round $k+r_j$ \quad $\bullet$ \quad batch $r_j$ consecutive outputs per port application};
\end{tikzpicture}
\caption{The open map $\Uopen$ processes all $M$ physical time bins in
one round. The delay $r_j$ lets us combine $r_j$ successive port
outputs in one controlled call to $F_j$.}\label{fig:feedback}
\end{figure}

\emph{Batching the oracle calls.}
For port $j$, group the source rounds into batches
$hr_j,\ldots,\min\{(h+1)r_j-1,n\}$, starting at $h=0$.
All outputs in a batch are ready before the first return at
$(h+1)r_j$. We apply $F_j$ once to their direct sum, retaining
any complementary output at its source label $k$. As in
\cref{fig:feedback}, a controlled swap routes the returning
component to the empty input at $k+r_j$, or to a distinct overflow
slot if $k+r_j>n$. Separate input, output and port labels make
these swaps disjoint and reversible.

Only sources with $k\le n-r_j$ return by round $n$, so
$\lfloor n/r_j\rfloor$ batches suffice for the endpoint.
A port whose complementary output is needed also processes the
last, possibly partial, batch. This gives
$\lfloor n/r_j\rfloor+1=\lceil(n+1)/r_j\rceil$ applications.
Appendix~\ref{sec:routing} accounts for the gates and registers.

\emph{Choice of window.}
Write $\window_w(z)=(1+\cdots+z^{w-1})/w$ and take
$K_0=2T\chi$ for the endpoint. On the large disk choose $n=2m$ and
$P=\window_{m+1}$. Then $\nu_{\rm clk}\le\sqrt2$ and $n-\deg P=m$.
The first $m+1$ coefficients are reproduced exactly and the remaining
weights lie in $[0,1]$. Cauchy's estimate bounds the error by
$\ee^{K_0}R_0^{-m}/(R_0-1)$, giving the second line of \eqref{eq:rounds}.

For the local disk we specialize the smoothing argument of
Low~\cite[Lemma~3.6]{mqsp}. Choose
\begin{equation}\label{eq:box}
 w=\lceil128/\rho\rceil,\quad m=\lceil C_{\rm win}(L+K_0)\rceil,\quad
 n=4mw,\qquad P=\window_{2mw+1}\window_w^m .
\end{equation}
Then $n-\deg P=m(w+1)$ and $\norm p_2^2\le\max_h p_h\le1/(2mw+1)$,
giving $\nu_{\rm clk}\le\sqrt2$. Deform the coefficient contour at
radius $1-1/n$ by moving the arc $|\arg z|\le\rho/3$ to radius
$1+\rho/3$ and inserting two radial segments. The swept region lies
in $\disk$. The pole at one has residue $-G(1)$, so the new integral
equals $Y_n-G(1)$.

The outer arc contributes $O(\ee^{K_0-\Omega(n\rho)})$ by
$|P(z)|\le |z|^{3n/4}$ and $|1-z|\ge\rho/3$. Elsewhere on the contour
$|1-z|\ge\rho/6$ and
\[
 |\window_w(z)|\le\max(1,|z|^{w-1})
 \min\left\{1,\frac{2\max(1,|z|)}{w|1-z|}\right\}.
\]
The minimum is at most $1/4$ and
$\max(1,|z|^{\deg P})|z|^{-n-1}=O(1)$.
The radial segments contribute $O(\ee^{K_0}4^{-m})$.
On the inner arc use contractivity and keep one box bounded by
$O(\rho/|1-z|)$. Writing $z=(1-1/n)\ee^{\ii\theta}$, we have
$|1-z|\ge2\sqrt{1-1/n}\sin(|\theta|/2)\ge|\theta|/2$ for $n\ge3$.
Thus the integral of $\rho/|1-z|^2$ is $O(1)$, leaving $O(4^{1-m})$.
This proves the estimate for sufficiently large $C_{\rm win}$.
\end{proof}

\subsection{Selection and accuracy of the loss record}\label{sec:record-proof}
\begin{proof}[Completion of the proof of \cref{cor:record}]
\emph{Selecting the records.}
Fix a physical step $\ell$ and evaluate all operators at $t_\ell^*$.
For the polynomial port \eqref{eq:Bpoly}, we retain the last label
of $N_2$ before applying $\WB$ to the advancing component.
Solving \eqref{eq:standard} on the two labels in the midpoint rule
gives the emitted amplitude
$\sqrt{\Delta_\ell\beta}(I-\zeta_B\WB)J_B y_\ell$.

For the balanced port \eqref{eq:B}, we prepare amplitudes
$(1,\sqrt{c_B})/\sqrt{1+c_B}$, select $I,\WB$ and undo the
preparation. The complementary row is
$\sqrt{1-\eta_B^2}\,\Pi_-$ up to a known sign. Applying it to
$v_{B,\ell}$ gives
\begin{equation}\label{eq:directdefect}
 E_{B,\ell}(\zeta_B)y_\ell=
 \frac{2\sqrt{\Delta_\ell\beta/c_B}\sqrt{1-\eta_B^2}}{1-\eta_B\zeta_B}
 \,\Pi_-J_B y_\ell .
\end{equation}
Since $\sqrt{1-\eta_B^2}/(1-\eta_B)=\sqrt{c_B}$, both ports give
$\sqrt{\Delta_\ell}\,C_B y_\ell$ at $z=1$. We retain the source
clock label $k$ even when a delayed batch supplies this output.

Write $y_\ell=(y_{\ell,D},y_{\ell,E})$. For balanced or absent
coupling, the decay output is
$\sqrt{2\Delta_\ell\Gamma}\,y_{\ell,E}$. For the polynomial
coupling, \eqref{eq:deficit} gives $\sqrt{\Delta_\ell\Gamma}\,y_{\ell,E}$.
In this case we attenuate the endpoint and direct record by
$1/\sqrt2$. The joint transfer at one is then $\Vh/\sqrt2$.
In all other cases it is $\Vh$. Thus the normalization $\nu$
is $\sqrt2\,\nu_{\rm clk}$ or $\nu_{\rm clk}$, respectively.

\emph{Growth of the records.}
For $|z|<1$, passivity includes the retained outputs. In particular,
the complementary row in section 5.1 satisfies
$\norm{D_jv_j}^2=\norm{v_j}^2-\norm{F_jv_j}^2$ and
$\norm{u_j}\le\norm{F_jv_j}$. To apply the same lemma on the
continuation disk, we bound the two records $e_\ell$ at each step by
\begin{equation}\label{eq:powerrec}
 \norm{e_\ell}^2\le C_1\big(\norm{x_\ell}^2-\norm{x_{\ell+1}}^2
                      +\Delta_\ell\chi'\norm{y_\ell}^2\big),
 \qquad T\chi'=O(L).
\end{equation}
Indeed the norm difference equals
$2\Delta_\ell\langle y_\ell,\Herm\mathcal M_\ell(z)y_\ell\rangle$.
The term $\Gamma/2$ retained in \cref{lem:growth} controls the decay
record. For direct loss, $c_B|\zeta_B-1|\le1/32$ implies
$1-\eta_B^2|\zeta_B|^2\ge(1-\eta_B^2)/2$. Using
$J_B^\dagger\Pi_-J_B=(I-B)/2$ in \eqref{eq:directdefect} yields
\[
 E_{B,\ell}^\dagger E_{B,\ell}\preceq
 4\Delta_\ell\,\frac{\beta}{c_B}
 \Rea\!\left(\frac{1+\eta_B\zeta_B}{1-\eta_B\zeta_B}\right)(I-B).
\]
This is controlled by the second term in \eqref{eq:B}. For the
polynomial port the squared row norm is at most
$2\Delta_\ell\beta(1+|\zeta_B|^2)=O(\Delta_\ell L/T)$ by
\cref{sec:delay}. Absorbing this bound and the negative terms in
\cref{lem:growth} into $\chi'$ proves \eqref{eq:powerrec}.

Summing over $\ell$ telescopes the norm differences.
The prefix bound gives $\max_\ell\norm{y_\ell}\le\ee^{2T\chi}\norm{x_0}$,
hence $\sum_\ell\norm{e_\ell}^2\le C_1(1+T\chi'\ee^{4T\chi})\norm{x_0}^2$.
The joint transfer is analytic on the disk and has norm $\exp(O(L))$.
Thus \cref{lem:clock} applies with $K_0=O(L)$ and gives the same
query counts as for the endpoint after a constant adjustment of
the tolerance.

\emph{Passage to continuous time.}
By \eqref{eq:energy-balance}, $\mathcal V^\dagger\mathcal V=I$.
For either factor $C'$ in \eqref{eq:emission}, of norm at most $c'$ and
modulus $\Omega_{C'}$, the $L^2$ error on unit inputs is bounded by
\[
 \sqrt T\left(\Omega_{C'}(\tau)
 +c'\left[\max_\ell\norm{x_\ell-x(t_\ell)}+\tau K_*\right]\right),
\]
since $I_\tau$ extends each midpoint value as a constant on its
bin and $\norm{\dot x(t)}\le K_*$. Applying \eqref{eq:griderr}
to every prefix and refining the grid gives the claimed error for
both records and the endpoint. For the endpoint alone,
\cref{cor:unit} uses only the discrete isometry.
\end{proof}

\section{Oracle lower bounds and bounded approximation}\label{sec:lower}

We prove the lower bounds in \cref{thm:main}, then treat ordinary
loss access and coupling at a prescribed decay rate.
Throughout, we vary one scalar signal and fix the other data, the
regularity bounds and the normalization. If the variable oracle
entries have trigonometric degree one in $\theta$, each rescaled block entry after $q$ calls
has degree at most $q$, including controls and adjoints. Averaging
over $\pm\theta$ gives a polynomial in $x=\cos\theta$ of degree
at most $q$ with unchanged error bound for targets depending only on $x$.

\subsection{Matching lower bounds for the three oracles}\label{sec:scalar}

For the heat kernel, Aggarwal and Alman~\cite[Theorem~1.2]{approx}
give the approximate degree on $[0,u]$ for $u\ge1$. We give a common
lower bound argument for heat and phase that also handles $1/3\le u<1$.

\begin{lemma}[Scalar approximation]\label[lemma]{lem:lb}
Let $u\ge 1/3$ and $L=\log(1/\eps)\ge2$. A polynomial approximating
$\ee^{-\ii ux}$ or $\ee^{-u(1-x)/2}$ to uniform error $1.01\eps$ on
$[-1,1]$ has degree $\Omega(d_{\HH}(u))$ or $\Omega(d_{\Di}(u))$,
respectively.
\end{lemma}
\begin{proof}
Both ranges have diameter greater than $2.02\eps$, so the degree $q$ is
positive. The real part of the first approximant alternates in sign at
successive extrema of $\cos(ux)$, giving $q=\Omega(u)$ for large $u$.
For the second, suppose $u\ge4L$. Its real part is at most $2.01\eps$
in magnitude on $[-1,1-2L/u]$ and at least $1-1.01\eps$ at $1$. Rescale
this shorter interval to $[-1,1]$. Chebyshev extremality gives
\[
 1-1.01\eps\le 2.01\eps\,T_q\!\left(\frac{1+L/u}{1-L/u}\right)
 \le 2.01\eps\,\exp(4q\sqrt{L/u}),
\]
so $q=\Omega(\sqrt{uL})$. Indeed, a real polynomial bounded by one on
$[-1,1]$ cannot exceed $T_q$ in magnitude at $z>1$. Otherwise subtracting
a multiple of the polynomial from $T_q$ to cancel the value at $z$
would leave all $q$ sign changes on the interval. We used
$(1+t^2)/(1-t^2)=\cosh(2\operatorname{arctanh}t)$ for $t=\sqrt{L/u}$.

Put $m=q+1$. The $m$th forward difference annihilates the polynomial
and has norm at most $2^m$ on the sampled values. For the phase, start
at zero with step $\min(1/m,\pi/u)$. For the heat kernel, start at one
with step $-2/m$. The geometric progressions give, respectively,
\[
 1.01\eps\ge\sin^m\!\left(\tfrac12\min\{u/m,\pi\}\right),
 \qquad 1.01\eps\ge\left[(1-\ee^{-u/m})/2\right]^m .
\]
Both bases are at least $c\min\{u/m,1\}$ for an absolute $c>0$.
Thus $L=O(q\log(\ee+q/u))$, which implies $q=\Omega(L/\log(\ee+L/u))$
by considering $q<L$ and $q\ge L$. For $u<4L$ this also gives
$q=\Omega(\sqrt{uL})$, since $\sqrt t\log(\ee+1/t)$ is bounded on $(0,4]$.
\end{proof}

\paragraph{Coherent transport and direct dissipation.}
On a stable level with all other terms zero, take $A=\cos\theta$ for
the phase, or $B=(1+\cos\theta)/2$ for the heat kernel. Use a rotation,
averaged with the identity for $B$, and apply \cref{lem:lb} with $u=a$
or $b$. For a general signed factor take $C/\sqrt\beta=\sin\theta$. Averaging also
over $\theta\mapsto\theta+\pi$ leaves only even harmonics and gives
a polynomial in $\cos(2\theta)$ of degree at most $\lfloor q/2\rfloor$,
with the same heat target since $\sin^2\theta=(1-\cos(2\theta))/2$.

\paragraph{Principal square-root access.}
A sign change of the factor can violate the promise that it is the
positive square root. We prove the same $\Omega(d_{\Di}(b))$ bound
for $b\ge1/3$ without asking for accuracy on a negative input.
Take $K/\beta=x^2$ and encode $x=\cos\theta\in[0,1]$ by a rotation.
Both signs of $\theta$ are allowed. Averaging the real part of the
rescaled amplitude over them gives a real polynomial $p$ of degree
at most $q$ with
\[
 |p(x)-\ee^{-bx^2}|\le\eps\quad(0\le x\le1),\qquad
 |p(x)|\le2\quad(-1\le x\le1).
\]
The second inequality uses only unitarity and the fixed normalization.
Since $1-\ee^{-1/3}>2\ee^{-2}$, the values at zero and one force $q\ge1$.

If $b\ge2L$, the even product $p(y)p(-y)$ defines a polynomial
$P(t)=p(\sqrt t)p(-\sqrt t)$ of degree at most $q$ in $t$.
We have $P(0)\ge(1-\eps)^2$ and $|P(t)|\le4\eps$ on $[L/b,1]$.
As in \cref{lem:lb}, Chebyshev extremality gives
\[
 \ee^{L/8}\le\frac{(1-\eps)^2}{4\eps}
 \le T_q\!\left(\frac{1+L/b}{1-L/b}\right)
 \le\exp(4q\sqrt{L/b}).
\]
Here $L\ge2$ gives the first inequality, and hence $q=\Omega(\sqrt{bL})$.

If $1/3\le b<2L$, center the product inside the promise interval. Put
\[
 Q(t)=\ee^{b/8}p\!\left(\frac{1+\sqrt t}{4}\right)
                p\!\left(\frac{1-\sqrt t}{4}\right).
\]
Again $\deg Q\le q$. For $0\le t\le1$ both arguments lie in $[0,1/2]$
and their squares sum to $(1+t)/8$. Thus
$\max_{0\le t\le1}|Q(t)-\ee^{-bt/8}|\le(2+\eps)\ee^{b/8}\eps$.
The forward difference of order $m=q+1$ at zero with step $1/m$ gives
\[
 \left(\frac{1-\ee^{-b/(8m)}}2\right)^m
 \le(2+\eps)\ee^{-3L/4}\le\ee^{-L/3}.
\]
The base is at least a constant times $\min\{1,b/m\}$. It follows
that $L=O(q\log(\ee+q/b))$. As in \cref{lem:lb} this yields
$q=\Omega(L/\log(\ee+L/b))$, which also controls $\sqrt{bL}$
in this range. In the first range $\sqrt{bL}$ dominates the precision
term, completing the proof.

\paragraph{Loss-weighted coupling.}
To recover the heat kernel from the coupled problem, we choose
a known decay rate large enough to resolve its fast transient
within the error tolerance. Take one level in each sector, zero
drift, $R=\sin\theta$,
$\Gamma=\gamma I$, $g=\gamma T=200\mu/\eps$ and $\lambda=\mu\sin^2\theta$.
In units of time $T$, the stable return amplitude satisfies
\[
 F''+gF'+g\lambda F=0,\qquad F(0)=1,\quad F'(0)=0.
\]
Contractivity gives $|F|\le1$, hence $|F'|\le\lambda$ by integration.
Solving $F'+\lambda F=-F''/g$ and integrating by parts gives
\[
 \left|F(1)-\ee^{-\lambda}\right|
 =\frac1g\left|-F'(1)+\lambda\int_0^1\ee^{-\lambda(1-t)}F'(t)\dt\right|
 \le 2\lambda/g\le0.01\eps .
\]
Since $R$ may be signed, averaging over $\theta\mapsto-\theta$ and
$\theta\mapsto\theta+\pi$ now gives the heat target in $\cos(2\theta)$
with $u=\mu$ to error
$1.01\eps$. Thus \cref{lem:lb} gives the claimed coupling lower bound.

\paragraph{Completion of the proof of \cref{thm:main}.}
The separate lower bounds for $A,B,R$ hold down to scale $1/3$.
Uncoupled spectator levels can enforce tight input norms. If the
scales sum to at least one, their largest is at least $1/3$. When some
scales are smaller than $1/3$, their costs are bounded by a constant
times the cost of that largest scale, since on $(0,1]$ both degree
functions are comparable to $1+L/\log(\ee+L/u)$. This proves the
total lower bound in \eqref{eq:total}.

\subsection{Bounded exponential approximation and ordinary loss access}
\label{sec:bounded-exponential}
To prove \cref{thm:informal-ordinary}, we use a constraint imposed
by ordinary $K/\beta$ access. The scalar input ranges over $[0,1]$,
but unitarity bounds the response on all of $[-1,1]$.

For $\nu>1$, let $n_\nu(b,\eps)$ denote the least degree of a real
polynomial $p$ satisfying
\begin{equation}\label{eq:bounded-exponential}
 \max_{0\le x\le1}|p(x)-\ee^{-bx}|\le\eps,\qquad
 \max_{-1\le x\le1}|p(x)|\le\nu .
\end{equation}
\begin{theorem}[Bounded approximation and ordinary access]\label[theorem]{thm:bounded-exponential}
Fix $\nu>1$ and $s\ge1$ with $s>\log\nu$. For $b\ge s$ and
$L=\log(1/\eps)\ge2$ we have $n_\nu(b,\eps)=\Theta_{\nu,s}(bL)$.
In particular $n_2(b,\eps)=\Theta(bL)$ for $b\ge1$, and
$n_{\ee}(b,\eps)=\Theta(bL)$ for $b\ge2$.

In \cref{prob:two} with ordinary $K/\beta$ in place of $B$, the
optimal worst-case total at normalization two is $\Theta(a+bL)$
for $b\ge1$. The upper bound allows time dependence. Constant
generators suffice for the lower bound.
\end{theorem}

\begin{proof}
\emph{Lower bound.}
We compare the error in \eqref{eq:bounded-exponential} on
$[0,s/b]$ with the value at $-s/b$, where the target exceeds the cap. First, if $q=\deg p$, then
\begin{equation}\label{eq:joukowski}
 |p(z)|\le\nu\ee^{q|z|}\qquad(z\in\mathbb C).
\end{equation}
Indeed $w^qp((w+w^{-1})/2)$ is a polynomial bounded by $\nu$ on the
unit circle, hence on the disk. Choose a root of $w+w^{-1}=2z$ with
$|w|\le1$. The other root is $1/w$, so
$|w|^{-1}\le |z|+\sqrt{1+|z|^2}=\exp(\operatorname{arsinh}|z|)\le\ee^{|z|}$.

Set $h(z)=p(sz/b)-\ee^{-sz}$. Then $|h|\le\eps$ on $[0,1]$ and
$|h(-1)|\ge\ee^s-\nu$. For $\rho_*=3+\sqrt8$, put
\[
 F(w)=h\!\left(\frac12+\frac{w+w^{-1}}4\right),\qquad
 M(\rho)=\max_{|w|=\rho}|F(w)|.
\]
The inner circle $|w|=1$ maps onto $[0,1]$ and $-\rho_*$ maps to $-1$.
On $|w|=\rho_*^2$ the argument of $h$ has modulus at most
$1/2+(\rho_*^2+\rho_*^{-2})/4=9$. Since $F$ is analytic on a neighborhood
of the closed annulus, Hadamard's three-circles theorem and
\eqref{eq:joukowski} give
\begin{equation}\label{eq:threecircles}
 (\ee^s-\nu)^2\le M(\rho_*)^2\le M(1)M(\rho_*^2)
 \le\eps\big(\nu\ee^{9sq/b}+\ee^{9s}\big).
\end{equation}
Taking logarithms in \eqref{eq:threecircles} yields $L=O_{\nu,s}(1+q/b)$. To absorb the constant,
integrate Bernstein's inequality $|p'(x)|\le\nu q/\sqrt{1-x^2}$ to get
\[
 0<1-\ee^{-1}-2\ee^{-2}\le p(0)-p(1/b)
 \le\nu q\arcsin(1/b)\le\frac{\pi\nu q}{2b}.
\]
Thus $q=\Omega_{\nu,s}(bL)$.

\emph{Circuit upper bound.}
Put $\nu_0=\min\{\nu,2\}$ and $r=(1+\nu_0)/2$. We need one
linear combination valid for all inputs. Let $U_\xi$ be the
time-ordered propagator of $-\ii(H(t)+\xi K(t))$. Since the data
are integrable and $K(t)\succeq0$, Low and Somma~\cite[Theorem~2,
Eq.~(10)]{lowSomma} with $c=\log r$ and tolerance $\eps/3$ give
a signal-independent measure $\lambda$ on $[-\Xi,\Xi]$ with
\[
 \left\|W(T)-\int U_\xi\,\dd\lambda(\xi)\right\|\le\eps/3,\qquad
 \norm\lambda_{\rm TV}\le r,\qquad
 \Xi=\frac2c\left(c+\log\frac{3(1+1/(2\pi))}{\eps}\right)=O_\nu(L).
\]
Duhamel's formula gives
$\norm{U_\xi-U_{\xi'}}\le|\xi-\xi'|\int_0^T\norm{K(t)}\dt\le b|\xi-\xi'|$.
Partition the interval into cells of width at most $\eps/(3rb)$.
Replacing each cell by its complex mass $w_h$ at a point $\xi_h$
costs at most $\eps/3$. Then $\Lambda=\sum_h|w_h|\le r$ and
$\Lambda>0$ by taking $H=K=0$.

Following~\cite[Theorem~4, Eq.~(13) and Sec.~5.1]{lowSomma}, we
implement all branches coherently using the Hermitian signal
\[
 \frac{\bigoplus_h(H(t)+\xi_h K(t))}{\alpha+\Xi\beta}
 =\frac{\alpha}{\alpha+\Xi\beta}\,I\otimes A(t)
 +\frac{\Xi\beta}{\alpha+\Xi\beta}\,\diag(\xi_h/\Xi)\otimes K(t)/\beta .
\]
The known diagonal is a contraction. A two-term convex combination
uses at most one controlled call to each active oracle, also in reverse.
The Hermitian and skew-Hermitian parts of $\ii H+K$ each inherit its
modulus $\Omega$. Thus $(1+\Xi)\Omega$ resolves the unscaled direct
sum on one grid. Applying \cref{thm:main,cor:unit} with only the
coherent port active gives a unit-normalized block within $\eps/(3r)$
of $\bigoplus_h U_{\xi_h}$, since time ordering preserves the direct sum.

We prepare amplitudes $\sqrt{|w_h|/\Lambda}$, apply the block and
the phases of $w_h$, then undo the preparation. We attenuate the
selected block by $\Lambda/\nu_0$. After rescaling by $\nu_0$ the
simulation error is at most $\Lambda\eps/(3r)$, giving total error
at most $\eps$. The weights and controls are known and require no
queries. Since $b\ge1$ and the new log precision is $L+O(1)$, the
total is $O_\nu(d_{\HH}(a+\Xi b))=O_\nu(a+bL)$.

\emph{Scalar reduction and converse.}
Set $H=0$ and encode $K/\beta=x=\cos\theta$ by a rotation. For any
$q$-query circuit average the real part of its rescaled output over
$\pm\theta$. Both signs are admissible for $x\ge0$. The resulting
polynomial has degree at most $q$ and approximates $\ee^{-bx}$ there.
For $x<0$ the circuit remains unitary, so the global bound is its
fixed normalization. Applied to our circuit this proves the degree
upper bound since $\nu_0\le\nu$. Conversely at normalization two
the degree lower bound gives $\Omega(bL)$ queries. Taking $K=0$
gives $\Omega(a)$ when $a\ge1$ by \cref{lem:lb}. Their maximum
controls the sum, and $bL$ absorbs $a<1$.
\end{proof}

The strict gap $s>\log\nu$ has a purpose. For fixed $b\le\log\nu$,
the Taylor polynomials of $\ee^{-bx}$ already obey the cap $\ee^b\le\nu$
on $[-1,1]$. The factorial remainder then gives degree
$O_b(L/\log L)$ as $L\to\infty$. In particular, the numerical cap
$\ee$ in~\cite[discussion following Eq.~(181)]{lowSomma} allows this
behavior at $b=1$.

\paragraph{Unit normalization.}
The slack in $r<\nu_0$ matters. At normalization one,
Gao and Ji~\cite[Proposition~6.13(ii)]{free}
give the stronger $\Omega(b/\sqrt\eps)$ query lower bound for ordinary
reflection access when $b\ge1$ and $0<\eps\le1/16$.

\subsection{Coupling at a prescribed decay rate}\label{sec:fixed}

In Appendix~\ref{sec:scalar} we chose $\gamma$ as a function of
the accuracy. When $\gamma$ is prescribed, we can treat $V$ either
as a coherent interaction or as a coupling weighted by decay.
We prove that the better bound is sharp, giving the full precision
dependence of the crossover in \cref{thm:informal-memory}.

\begin{theorem}[Fixed scalar decay]\label[theorem]{thm:fixed}
In \cref{prob:memory} let $\Gamma=\gamma I$ with $\gamma>0$, let the diagonal-sector dynamics
be known, and let $V(t)/J$ be the only queried block, with $\norm{V(t)}\le J$.
Put $s=JT$, $g=\gamma T$, $\mu=s^2/g$ and $s_*=\min\{s,\mu\}$.
For $s_*\ge1$ and $L\ge2$, the worst-case query complexity for the full
propagator, with known oracle-independent normalization in $[1,2]$, is
\[
 \Theta\!\left(\min\{d_{\HH}(s),d_{\Di}(\mu)\}\right).
\]
The lower bound holds for zero drift and a constant scalar coupling.
\end{theorem}
\begin{proof}
Use \cref{thm:main} either with $R=V/J$ and $\omega=J/\sqrt\gamma$,
or with the off-diagonal Hamiltonian divided by $J$ as the coherent
signal. The latter uses the coupling block and its adjoint controlled
on the sector, keeping the decay in the known dynamics.

For the lower bound take $V=Jx$ with $x=\cos\theta$ encoded by a rotation.
Starting from $(x_D,x_E)=(1,0)$, let $F_x$ be the $\cD$ component
in units of time $T$. Eliminating the $\cE$ component in
\eqref{eq:memory} gives the return amplitude $f(x)=F_x(1)$, where
\[
 F_x''+gF_x'+s^2x^2F_x=0,\qquad F_x(0)=1,\quad F_x'(0)=0.
\]
Since $f$ is even, averaging the real part over $\pm\theta$ and
then $\pm x$ gives an even polynomial $p$ of degree at most $q$
with $\norm{p-f}_{[-1,1]}\le\eps$.

\emph{Constant accuracy.}
Set $x_*=\max\{1,\sqrt g\}/s\le1$. Integration gives $F_{x_*}=1-\mathcal J F_{x_*}$
with
\[
 (\mathcal J\phi)(t)=\frac{\max\{1,g\}}{g}
 \int_0^t (1-\ee^{-g(t-r)})\phi(r)\,\dd r .
\]
Let $a_*=(\mathcal J1)(1)=\max(1,g)(g-1+\ee^{-g})/g^2$.
The kernel decreases with $g$ up to $g=1$ and increases thereafter,
so $\ee^{-1}\le a_*\le1$. Convexity gives $(\mathcal J1)(r)\le r a_*$.
Since the kernel at $t=1$ decreases in $r$, we obtain
$(\mathcal J^2 1)(1)\le a_*^2/2$. Substituting once more gives
$F_{x_*}=1-\mathcal J1+\mathcal J^2 F_{x_*}$. Since $F_{x_*}\le1$,
\[
 f(0)-f(x_*)\ge a_*-a_*^2/2\ge\ee^{-1}-\ee^{-2}/2>2\ee^{-2}.
\]
Changing $x$ from zero to $x_*$ changes the rotation in norm by at most
$\arcsin x_*\le\pi x_*/2$. Telescoping the circuit and using normalization
at most two gives $q=\Omega(1/x_*)=\Omega(\min\{s,\sqrt\mu\})$.

\emph{Time scale.}
Put $L_*=\min\{L,\mu/2,g/64\}$. We claim
\begin{equation}\label{eq:fixedtime}
 q=\Omega(\sqrt{\mu L_*})=\Omega(\min\{s,\mu,\sqrt{\mu L}\}).
\end{equation}
If $L_*<2$, then $\sqrt{\mu L_*}\le\min\{\sqrt{2\mu},s/8\}$
and the preceding bound suffices. Otherwise put
$x_c=\sqrt{L_*/(2\mu)}\le1/2$. With $y^2=g^2/4-s^2x^2$ the solution is
\[
 f(x)=\ee^{-g/2}\left(\cosh y+\tfrac g2\,\sinh(y)/y\right).
\]
If $s|x|\le g/\sqrt8$, take $y\ge g/\sqrt8$. Then $g/(2y)\le\sqrt2$
and $g/2-y\ge\mu x^2$, so $|f(x)|\le1.21\ee^{-\mu x^2}$.
Otherwise $|\Rea y|\le g/\sqrt8$ and $\sinh(y)/y=\int_0^1\cosh(ty)\dt$,
giving $|f(x)|\le(1+g/2)\ee^{-(1/2-1/\sqrt8)g}\le\ee^{-L_*/2}$
for $g\ge128$. Applying Chebyshev extremality in $x^2$ on $[x_c^2,1]$
therefore gives
\[
 \ee^{L_*/6}\le
 \frac{1-\ee^{-2}}{1.21\ee^{-L_*/2}+\ee^{-L_*}}
 \le\frac{|p(0)|}{\norm{p}_{[x_c,1]}}
 \le T_{\lfloor q/2\rfloor}\!\left(\frac{1+x_c^2}{1-x_c^2}\right)
 \le\ee^{2qx_c}.
\]
This proves \eqref{eq:fixedtime}.

\emph{Precision scale.}
For $L\ge s_*$, \eqref{eq:fixedtime} gives $q=\Omega(s_*)$. To apply a
finite difference without cancellation, let $\sigma$ start at a fair
sign and switch at Poisson rate $g/2$. Put $Y_r=s\int_0^r\sigma(t)\dt$
and $Y=Y_1$. The two masses $\E[\ee^{tY_r}\mathbf1_{\{\sigma(r)=\pm1\}}]$
start at $1/2$ each. Conditioning over the next time increment gives
diagonal growth rates $\pm st$ and exchange rate $g/2$, so
\[
 \psi(t)=\E\ee^{tY}=v^\top\exp\!\bmat{st-g/2&g/2\\g/2&-st-g/2}v,
 \qquad v=2^{-1/2}(1,1)^\top .
\]
At $t=\ii x$ the sum of the masses satisfies the equation for $F_x$
by eliminating their difference. By symmetry
$f(x)=\E\cos(xY)$. We show
\[
 \Pr\{s_*/4\le Y\le10s_*\}\ge0.01\ee^{-13s_*}.
\]
For $g\le s$, the atom at $s=s_*$ has mass $\ee^{-g/2}/2$.
Otherwise $s_*=\mu\le g$. For real $t$, the top eigenvector has nonnegative
entries and hence squared overlap at least $1/2$ with $v$. Thus
\[
 \tfrac12\exp\!\left[\tfrac g2(\sqrt{1+4t^2\mu/g}-1)\right]
 \le \psi(t)\le\ee^{\mu t^2}.
\]
At $t=2$ the lower exponent is
$8\mu/(\sqrt{1+16\mu/g}+1)\ge(\sqrt{17}-1)\mu/2$.
On $Y<\mu/4$ the contribution to $\psi(2)$ is at most
$\ee^{\mu/2}$. Since $\mu\ge1$, this leaves
$\psi(2)-\ee^{\mu/2}\ge0.15\ee^{3\mu/2}$. Cauchy--Schwarz gives
\[
 \Pr(Y\ge\mu/4)\ge
 \frac{(\psi(2)-\ee^{\mu/2})^2}{\psi(4)}\ge0.02\ee^{-13\mu}.
\]
Subtracting $\Pr(Y>10\mu)\le\ee^{-50\mu}\psi(5)\le\ee^{-25\mu}$
proves the probability estimate.

Take the least even integer $m>\max\{q,10s_*\}$. The $m$th difference at
$-1$ with step $2/m$ annihilates $p$ and sends $\cos(xY)$ to
$(-1)^{m/2}2^m\sin^m(Y/m)$. Evenness and $\sin z\ge z/2$ on $[0,1]$ give
\[
 \eps\ge\E\sin^m(Y/m)\ge0.01\ee^{-13s_*}\left(\frac{s_*}{8m}\right)^m .
\]
As $m=O(q)$, this yields $L=O(q\log(\ee+q/s_*))$. Hence
$q=\Omega(L/\log(\ee+L/s_*))$, matching the upper bound evaluated at
the smaller argument $s_*$ for $L\ge s_*$. For $L\le s_*$ the upper bound is
$O(\min\{s,\sqrt{\mu L}\})$, already matched by \eqref{eq:fixedtime}.
\end{proof}

\section{Implementing the known open propagation}\label{sec:gates}
We implement $\Uopen$ in \cref{lem:clock} by a Fourier transform
over the time bins and a correction for the initial condition.
Under the assumptions following \cref{thm:main}, we can coherently
diagonalize $\Gamma$, compute its eigenvalues, select sectors and
extend the port embeddings. First take $M$ equal bins of length
$\tau=T/M$ with $M$ a power of two.

For nonzero drift we first change variables to $U_f(t)^\dagger x(t)$
using the known drift propagator~\cite{lowWiebe}. We conjugate $A,B$
by $U_f$ and replace $R$ by $U_{f,E}^\dagger R U_{f,D}$, where the
subscripts denote sector restrictions. Since $U_{f,E}$ commutes
with $\Gamma$, the coupling retains its factorization. We discretize
in this frame, using its regularity bounds in \eqref{eq:griderr}.
We restore the endpoint with $U_f(T)$ and the decay record with
$U_{f,E}$ at each midpoint. For direct loss, extend $U_f$ to a unitary
$Q_B$ satisfying $Q_B J_B=J_B U_f$. The reflection
$Q_B^\dagger\WB Q_B$ gives the output factor $Q_B^\dagger C_B U_f$
in \eqref{eq:emission}, so $Q_B$ restores the physical output channels.
We count these frame changes separately.

\subsection{Reduction to scalar rotations}
We stack the known couplings into $S_{\rm op}$ and include empty
inputs for the complementary outputs. Up to fixed output signs,
the open step \eqref{eq:mid} becomes
\begin{equation}\label{eq:bright}
 \begin{aligned}
 x_{\ell+1}-x_\ell&=-\tau S_{\rm op}^\dagger S_{\rm op}y_\ell+
               \sqrt{2\tau}\,S_{\rm op}^\dagger u_\ell,\\
 v_\ell&=u_\ell-\sqrt{2\tau}\,S_{\rm op}y_\ell .
 \end{aligned}
\end{equation}
Each basic port \eqref{eq:standard} contributes $S_j$, with the
output sign reversed. For balanced or absent coupling we add
$\sqrt\Gamma$ on $\cE$ with zero input. The polynomial coupling
\eqref{eq:Vopen} already includes decay. Its two pairs of rows are
\[
 \frac1{\sqrt2}\bmat{\omega J_D\\ \omega J_D}
 \quad\text{on }\cD,\qquad
 \frac1{\sqrt2}\bmat{\ii J_E\sqrt\Gamma\\ J_E\sqrt\Gamma}
 \quad\text{on }\cE .
\]
We feed the first input of each pair. The negative of the second
$\cD$ output gives $v_D$, and the first $\cE$ output gives $v_E$.
The other two outputs realize \eqref{eq:deficit}. In particular,
the second $\cE$ output is $-J_E\sqrt{\tau\Gamma}\,y_{\ell,E}$,
giving the record in Appendix~\ref{sec:record-proof} after undoing
the sign and embedding.

The rates of $S_{\rm op}^\dagger S_{\rm op}$ add across ports.
On $\cD$ and on a $\Gamma$ eigenmode in $\cE$ with eigenvalue
$\gamma_h$, respectively, they are
\[
 (\lambda_D,\lambda_{E,h})=(\alpha+\lambda_B)(1,1)+
 \begin{cases}
  (\omega^2/c_V,(1+c_V)\gamma_h),&\text{balanced coupling},\\
  (\omega^2,\gamma_h),&\text{polynomial coupling},\\
  (0,\gamma_h),&\text{no coupling}.
 \end{cases}
\]
Here $\lambda_B=2\beta/c_B$ for balanced loss and $\lambda_B=\beta$
otherwise. This also covers the mixed choices in \cref{sec:delay}.

For an eigenvector of rate $\lambda>0$, rotate the ports so that
one coordinate is its normalized image under $S_{\rm op}/\sqrt\lambda$.
The orthogonal coordinates pass through unchanged. On the active
coordinate, \eqref{eq:bright} reduces to the scalar rotation
\begin{equation}\label{eq:rotation}
 \bmat{x_{\ell+1}\\v_\ell}=\bmat{r&q\\-q&r}\bmat{x_\ell\\u_\ell},
 \qquad r=\frac{1-\tau\lambda/2}{1+\tau\lambda/2},\quad q=\sqrt{1-r^2}.
\end{equation}
For $\lambda=0$ we use the identity. To process all bins at once,
we solve the periodic recurrence and restore the initial condition
by a single reflection.

\begin{lemma}[A scalar time-bin circuit]\label[lemma]{lem:fft}
For $\lambda>0$ let $Z_M$ be the cyclic forward shift on the time
bins and set $a_0=r^M$, $s_0=\sqrt{1-a_0^2}$ and
$g_\ell=q r^{M-1-\ell}/s_0$. The map from $(x_0,u)$ to $(x_M,v)$
in \eqref{eq:rotation} factors as
\begin{equation}\label{eq:fft}
 \left(1\oplus (rI-Z_M)(I-rZ_M)^{-1}\right)
 \bmat{a_0&s_0\bra g\\ s_0\ket g&I-(1+a_0)\ket g\bra g}.
\end{equation}
\end{lemma}
\begin{proof}
Iterating \eqref{eq:rotation} gives the block matrix
$\left(\begin{smallmatrix}a_0&s_0\bra g\\-s_0\ket f&D_M\end{smallmatrix}\right)$
with $f_\ell=qr^\ell/s_0$ and $D_M$ lower triangular. Setting
$x_M=x_0$ gives the periodic map
$\mathcal Q_M=D_M-(1+a_0)\ket f\bra g$. Solving the same recurrence
with the cyclic shift gives $\mathcal Q_M=(rI-Z_M)(I-rZ_M)^{-1}$.
Unitarity of the open map implies $D_M\ket g=a_0\ket f$, hence
$\mathcal Q_M\ket g=-\ket f$. Multiplication proves \eqref{eq:fft}.
\end{proof}

For $N_{\rm seg}$ continuity intervals, compose the open maps on
separate dyadic grids with a shared physical register. Use each
interval's duration, bin count and error $\xi/N_{\rm seg}$. The
oracle acts on all time labels at once.

\subsection{Gate, space and precision accounting}\label{sec:routing}
On the initial channel and $\ket g$, the right factor in
\eqref{eq:fft} is a sign flip on $\ket g$ followed by a rotation
through $\arccos a_0$. The amplitudes proportional to $r^\ell$
factor over the bits of $\ell$. Bit complementation reverses their
order. A Fourier transform, a diagonal phase and an inverse transform
implement the left factor.

In addition to the grid conditions in \cref{sec:delay}, take
$\tau\lambda_{\max}\le1$ for the largest open rate. For local error
$\xi\le1$, replace the scalar rotation circuit by the identity when
$\lambda T\le c\xi^2$ for a small absolute $c$. Indeed,
$1-a_0=O(\lambda T)$, $s_0=O(\sqrt{\lambda T})$ and
$\norm{D_M-I}\le |1-r|+Mq^2=O(\lambda T)$. We retain the fixed
signs and routing in either case.

Otherwise $1-r=\Omega(\xi^2/M)$ bounds the Fourier denominator
from below and $s_0=\Omega(\xi)$. Repeated squaring amplifies
roundoff by at most $O(M)$, so $O(\log(M/\xi))$ bits suffice for
the dimensionless rates and rotations. In particular, assume
coherent access to each nonnegative contribution to $\tau\lambda$.
Absolute error $O(\xi^4/M)$ in each gives $O(\xi^2/\sqrt M)$ error
in the vector of square roots, hence $O(\xi)$ after normalization
on retained channels.

For fixed $N_{\rm seg}$, the cost $C_{\rm free}(\xi)$ of one open
map is polynomial in $\log(M/\xi)$ times the stated access costs.
For \eqref{eq:box}, classical convolution gives the clock coefficients
in polynomial time. Since $\norm p_2\ge1/\sqrt{n+1}$, polynomially
small coefficient errors suffice. A binary tree prepares the clock
in $O(n)$ rotations.

For the swaps in Appendix~\ref{sec:clock-proof}, range comparisons
and offsets route clock label $k$ to $k+r_j$. We keep source labels
on emissions and uncompute the offsets. Clock and time labels
with port, direction, defect and overflow flags use
$O(\log M+\log(n+1))$ qubits beyond arithmetic workspace.

To meet the $\eps/(3\nu)$ implementation budget in \cref{sec:delay},
we telescope over $O(n+1)$ calls and rotations and take
$\xi=\Theta(\eps/(\nu(n+1)))$ with a sufficiently small constant.
For approximate oracles this tolerance applies to the unitaries
and their adjoints. Excluding signals and frame changes, we obtain
\begin{equation}\label{eq:gatecost}
 O\left((n+1)\left[C_{\mathrm{free}}(\xi)+\polylog((n+2)M/\eps)\right]\right)
\end{equation}
with efficient embedding, flag and clock controls. Add the signal
costs using \eqref{eq:costs}.

\section{Clock error and time-grid error}\label{sec:examples}
We compare \eqref{eq:gridiso} and \eqref{eq:iso} at fixed clock
length for $\ket0\in\cD$ and $\ket1\in\cE$ in a two-level system.
For $T=1$, $\alpha=0.6$, $\beta=64$, $\omega=0.9$, $\Gamma=6$
and $H_f=0$, take $\theta=0,0.47,1.1$ on successive equal thirds,
$A=\cos\theta\,\sigma_x+\sin\theta\,\sigma_z$,
$B=\ee^{\ii\theta\sigma_x}\ket0\bra0\ee^{-\ii\theta\sigma_x}$ and
$R=\ee^{\ii\theta}\cos(0.3+\theta)$.
For this projection $B$, we use $J_B x=(x,0)$ and the reflection
$\WB=\left(\begin{smallmatrix}B&I-B\\I-B&-B\end{smallmatrix}\right)$.

For $\eps=10^{-3}$, only direct loss is balanced, with
$c_B=\sqrt{b/L}$. Equation~\eqref{eq:choice} gives
$(r_A,r_B,r_V)=(6,1,4)$. We take $n=240$ and
$P=\window_{121}\window_{10}^6$, using smaller window constants
than in \eqref{eq:box}. Since $\deg P=174$, \eqref{eq:moment}
holds through $d=66$. Before amplification we use $(40,241,60)$
applications of the three ports. Only the direct record requires
the last batch, since the polynomial coupling emits its decay
record in the open map (Appendix~\ref{sec:clock-proof}).

Let $X$ denote the amplified block in \eqref{eq:amplification} and
set $Z_\tau=I_\tau^\dagger\mathcal V$ with $I_\tau$ from \cref{cor:record}.
Orthogonal projection onto the bin space gives
\[
 \norm{I_\tau X-\mathcal V}^2
 =\norm{(X-Z_\tau)^\dagger(X-Z_\tau)+I-Z_\tau^\dagger Z_\tau}.
\]
The last term measures the part of the record outside the bin space.
\begin{center}
\begin{tabular}{@{}rcc@{}}
\toprule
Time bins $M$ & Discrete error $\norm{X-\Vh}$
 & Continuous error $\norm{I_\tau X-\mathcal V}$\\
\midrule
$384$      & $1.52\times10^{-6}$ & $5.2709\times10^{-2}$\\
$24\,576$  & $1.52\times10^{-6}$ & $8.2438\times10^{-4}$\\
\bottomrule
\end{tabular}
\end{center}
The endpoint error is below $3\times10^{-6}$ even on the coarse grid.
Refinement improves the continuous record at fixed query cost.
\end{document}